\documentclass[reqno,10pt]{amsart}
\usepackage{amsmath,amssymb,enumerate}
\usepackage[mathscr]{euscript}

\theoremstyle{plain}
\newtheorem{theorem}{Theorem}[section]
\newtheorem{proposition}[theorem]{Proposition}
\newtheorem{lemma}[theorem]{Lemma}

\theoremstyle{definition}
\newtheorem{definition}[theorem]{Definition}

\theoremstyle{remark}
\newtheorem{remark}[theorem]{Remark}

\numberwithin{equation}{section}
\numberwithin{theorem}{section}

\newcommand{\mc}[1]{{\mathcal #1}}

\newcommand{\bb}[1]{{\mathbb #1}}
\newcommand{\mf}[1]{\mathfrak{#1}}

\DeclareMathOperator{\tr}{Tr}

\newcommand{\ad}{\mathop{\rm ad}\nolimits}

\newcommand{\si}{\mathop{\rm l}\nolimits}
\newcommand{\de}{\mathop{\rm r}\nolimits}

\newcommand{\Dom}{\mathop{\rm Dom}\nolimits}

\newcommand{\gap}{\mathop{\rm gap}\nolimits}

\newcommand{\Span}{\mathop{\rm Span}\nolimits}
\newcommand{\Spec}{\mathop{\rm Spec}\nolimits}

\newcommand{\Ran}{\mathop{\rm Ran}\nolimits}

\newcommand{\re}{\mathop{\rm Re}\nolimits}
\newcommand{\im}{\mathop{\rm Im}\nolimits}

\newcommand{\upbar}[1]{\,\overline{\! #1}}
\newcommand{\plus}{+}

\renewcommand{\epsilon}{\varepsilon}

\def\tpl{{| \mskip -1.5mu | \mskip -1.5mu |}}
\newcommand{\vertiii}[1]{{\tpl #1 \tpl}}

\newcommand{\classic}[1]{\mathsf{#1}}

\DeclareSymbolFont{sfletters}{OML}{cmbrm}{m}{it}
\DeclareMathSymbol{\sfrho}{\mathord}{sfletters}{"1A}

\begin{document}

\dedicatory{To Claudio Landim, as a gentle introduction to quantum mechanics}

\title[Intertwining between quantum and classical semigroups]
{Intertwining between bosonic and classical Ornstein-Uhlenbeck semigroups}

\author [L.\ Bertini]{Lorenzo Bertini}
\address{Lorenzo Bertini 
\hfill\break \indent
Dipartimento di Matematica, Universit\`a di Roma La Sapienza,
\hfill\break \indent
I-00185 Roma, Italy}
\email{bertini@mat.uniroma1.it}

\noindent


\begin{abstract}
  A basic fact of quantum optics is that the Schr\"odinger evolution
  induced by harmonic oscillators preserves the set of coherent states
  and in fact the evolution of a coherent state is obtained by solving
  the classical equations. We here provide a dissipative counterpart
  to this statement by showing that the Glauber-Sudarshan
  representation of density matrices as superposition of coherent
  states intertwines the bosonic Ornstein-Uhlenbeck semigroup and an
  appropriate classical Ornstein-Uhlenbeck semigroup on the phase
  space. To properly formulate this result, we show that the normal
  order map that defines the Glauber-Sudarshan representation is
  actually a contraction between suitable Gaussian Hilbert spaces of
  observables.  As an application, we prove bosonic Ornstein-Uhlenbeck
  operators are sectorial and characterize their spectrum.
\end{abstract}

\maketitle
\thispagestyle{empty}

\section{Introduction}
\label{sec:int}

Quantum Markov semigroups are the non-commutative counterpart of
classical Markov semigroups and describe the irreversible time
evolution of open quantum systems in the Markovian approximation
\cite{GKS76, Lindblad76, SL}. Within this class, bosonic
Ornstein-Uhlenbeck semigroups, also referred to as Gaussian or
quasi-free quantum Markov semigroups, are the non-commutative
counterparts of classical diffusion processes with linear drift and
constant diffusion matrix. Originated in the early studies of damped
quantum harmonic oscillators and quantum Fokker-Planck equations in
quantum optics and statistical mechanics \cite{Agarwal71, Davies77,
  Lax66, Lindblad76, Vanheuverzwijn78}, they connect naturally with
the algebraic structure induced by the canonical commutation
relationships, such as Weyl operators and Bogoljubov transformations.
As this algebraic structure allows explicit computations, they have
been extensively analyzed in the mathematical literature regarding
their invariant states, decoherence, and ergodic properties
\cite{Ag:Fa:Po, Be:DS:Po, CM1, CFL, Fa:Po, Fa:Po:Sa:Um, Gi:Po}.
In particular, when restricted to suitable maximal abelian subalgebras,
bosonic Ornstein-Uhlenbeck semigroups reduce to classical
Ornstein-Uhlenbeck or birth and death semigroups
\cite{Be:DS:Po, carbone fagnola, CFL}.
We here consider bosonic Ornstein-Uhlenbeck semigroups on the full
non-commutative algebra and, by taking advantage of the underlying
coherent-state structure, we establish an intertwining to classical
Ornstein-Uhlenbeck semigroups on the phase space.

Let $|v\rangle$, $v\in\bb C$, be the coherent states associated to a
quantum harmonic oscillator. The unitary Schr\"odinger evolution
generated by a quadratic Hamiltonian preserves the set of coherent
states, and the evolution of $|v\rangle$ is obtained by solving the
classical linear equations of motion on the phase space. In the
presence of dissipation, pure states evolve into mixed states, so
coherent states are no longer preserved individually. Nevertheless,
according to the Glauber-Sudarshan representation \cite{Glauber,
  Sudarshan}, any density matrix $\rho$ can be represented as a
superposition of coherent-state projectors,
\begin{equation}
  \label{eq:coe}
  \rho
  =\frac{1}{\pi}\int\!dv\, p_\rho(v)\, |v\rangle\langle v|,
\end{equation}
where $p_\rho$ is obtained by writing $\rho$ as a formal power series
of the creation and annihilation operators in anti-normal order,
namely $p_\rho(v)=\sum_{h,k}\rho_{h,k}v^h\upbar v^k$ whenever
$\rho=\sum_{h,k}\rho_{h,k}a^h(a^*)^k$. In the physical jargon, any
density matrix is diagonal in the overcomplete basis of the coherent
states \cite{MandelWolf}. The main achievement of the present work is
to provide a mathematically sound formulation of the dissipative
counterpart to the classical evolution of coherent states, which in
the physical literature \cite{Agarwal71, MandelWolf} is expressed
as follows: if $\rho_t = \rho P_t$ evolves under the
action of a bosonic Ornstein-Uhlenbeck semigroup $P_t$, then
\begin{equation}\label{eq:coet}
  \rho_t
  = \frac{1}{\pi}\int\!dv\, p_\rho(v)\,
  |v\rangle\langle v| P_t
  = \frac{1}{\pi}\int\!dv\, p_{\rho_t}(v)\,
  |v\rangle\langle v|,
\end{equation}
where the corresponding Glauber-Sudarshan weight $p_{\rho_t}(v)$
evolves according to a classical Ornstein-Uhlenbeck semigroup on the
phase space, namely it solves a Fokker-Planck equation with a linear
drift and constant diffusion.

In order to give a precise mathematical meaning to \eqref{eq:coet},
one must first make sense of the Glauber-Sudarshan representation
\eqref{eq:coe} itself. In fact, from a mathematical standpoint, the
convergence of the integral in \eqref{eq:coe} and a proper definition
of $p_\rho$ are delicate issues: in general, $p_\rho$ is neither
positive nor an integrable function, and can fail to exist even as a
tempered distribution \cite{MandelWolf, Co:Ro}. To bypass these
pathologies, we adopt the dual perspective of the optical equivalence
theorem \cite{MandelWolf, Sudarshan} and formulate the
Glauber-Sudarshan correspondence on the space of observables
rather than on density matrices. Writing an observable $f$ as a
polynomial in normal order, $f = \sum_{h,k} f_{h,k} (a^*)^k a^h$, the
normal order map $\Phi_+ f (z) := \sum_{h,k} f_{h,k} z^h \upbar{z}^k$
acts as the formal transpose of $\rho \mapsto p_\rho$.
As the next step, rather than considering $\Phi_+$ on bounded
operators, we equip the space of observables with the
Gel'fand-Naimark-Segal inner product $\tr(\varrho f^* g)$ induced by a
bosonic Gaussian state $\varrho$ and endow the classical phase space
with a suitable Gaussian probability. In this setting, $\Phi_+$, as
initially defined on polynomials in $a, a^*$, extends to a contraction
$\Phi$ from the resulting quantum $L^2$ space to the classical $L^2$
space on the phase space, in particular well-defined for any
observable $f$ in the Hilbert space.  To actually carry out this
program, we work in a basis in which the quadratic Hamiltonian
associated to $\varrho$ is diagonal, which is achieved by a Bogoljubov
transformation; in this adapted basis, corresponding to squeezed
coherent states, the state $\varrho$ is represented by a true
Gaussian probability on the phase space.

When $\varrho$ is the stationary state of a bosonic Ornstein-Uhlenbeck
semigroup $P_t$, the contraction property mentioned above allows to
give a well-defined formulation of \eqref{eq:coet}. Indeed, we
construct a classical Ornstein-Uhlenbeck semigroup $\classic{P}_t$ on
the phase space that is intertwined with $P_t$ on the stationary $L^2$
space via
\begin{equation}
  \label{eq:coet'}
  \Phi \circ P_t = \classic{P}_t \circ \Phi.
\end{equation}
Explicitly, the classical generator shares the same linear drift
matrix $B$ as the bosonic generator, while its diffusion matrix is
obtained by modifying the quantum noise matrix $Q$ through a
symplectic correction induced by the covariance of $\varrho$. In
standard quantum optics treatments \cite{Agarwal71, GardinerZoller,
  MandelWolf}, converting the master equation into a Fokker-Planck
equation via bare normal ordering can lead to a diffusion matrix with
negative eigenvalues in the presence of squeezing or phase-sensitive
baths. Here, by adapting the normal ordering to the Bogoljubov
transformation that brings the quadratic Hamiltonian of the stationary
state into diagonal form, the shifted classical diffusion matrix is
always guaranteed to be positive, so \eqref{eq:coet'} holds with a true 
diffusion semigroup on the phase space.

We finally outline the organization of the paper and highlight the
main mathematical results.
After reviewing the relevant background material, in
Section~\ref{sec:gl} we introduce the normal and anti-normal order
maps, proving that they extend to contractions between the corresponding
non-commutative and classical $L^2$ spaces, see Theorem~\ref{teo:ga}.
This provides a mathematically sound formulation of the
Glauber-Sudarshan representation \eqref{eq:coe}.
Section~\ref{sec:bos} is devoted to classical and bosonic
Ornstein-Uhlenbeck semigroups, adopting a notation that makes
transparent their relation. We provide a direct, self-contained
construction of the semigroup as a conservative quantum Feller
semigroup on the $C^*$-algebra of compact operators, see
Theorem~\ref{t:sg}.
In Section~\ref{s:l2}, assuming the existence of a stationary normal
state, we consider the bosonic Ornstein-Uhlenbeck semigroup on the
corresponding $L^2$ spaces and explicitly characterize the adjoint
semigroup and its generator.
These ingredients are combined in Section~\ref{sec:th} to establish
the main result, the intertwining relationships between quantum
and classical semigroups, giving a precise mathematical meaning to
\eqref{eq:coet'}, see Theorem~\ref{teo:int}.
Finally, in Section~\ref{sec:sp}, we exploit this correspondence
together with the results on the classical case in \cite{CFMP, MPP},
to analyze the sectorial and spectral properties of the bosonic
Ornstein-Uhlenbeck generator, as an operator on Gaussian Hilbert
spaces. Under a non-degeneracy condition on the noise, we prove that
it is sectorial, identifying its sharp angle of sectoriality, show the
compactness of its resolvent and semigroup, and recover the
characterization of its spectrum, recently obtained in \cite{Fa:Li},
as linear combinations of the eigenvalues of the underlying drift
matrix $B$ with positive integer coefficients.

Throughout, classical objects on the phase space are denoted by
sans-serif symbols, e.g.\ $\classic{C}$, $\classic{L}$,
$\classic{P}_t$, $\classic{W}$, $\sfrho$, while their quantum
counterparts are denoted by standard italic or calligraphic
symbols, e.g.\ $C$, $L$, $P_t$, $W$, $\varrho$.

\section{The Glauber-Sudarshan representation as a
  contraction}
\label{sec:gl}

In this section we introduce the symplectic and algebraic
setting, construct the normal and anti-normal order maps on
Gaussian Hilbert spaces, and prove that they extend to
contractions.

\subsection*{Basic notation}

Given $m\in\bb N$, we employ the following standard multi-index
notation.  For $h,k \in \bb Z_+^m$ and $v\in\bb C^m$, we denote
$|h|:= h_1+\cdots +h_m$, $h!:=h_1!\cdots h_m!$, $h\le k$ if
$h_1\le k_1$,\dots, $h_m\le k_m$, $v^h := v_1^{h_1}\cdots v_m^{h_m}$,
and $\binom {k}{h} := \binom {k_1}{h_1}\cdots \binom {k_m}{h_m}$.

Given an $\ell\times r$ matrix $M$ with entries in $\bb C$ we denote
by $\upbar M$, $M^\intercal$, and $M^+$, the complex conjugate,
transpose, and the Hermitian conjugate of $M$, respectively.  Namely,
if $M=(M_{ij})_{i,j}$, then $\upbar M=(\upbar M_{ij})_{i,j}$,
$M^\intercal=(M_{ji})_{i,j}$, and $M^\plus=(\upbar M_{ji})_{i,j}$.
Matrices that are scalar multiples of the identity are simply
denoted by the scalar.

\subsection*{Symplectic structure}

For $m\in\bb N$ we introduce the real $2m$-dimensional Euclidean space
$\mathcal{R}$ as $\bb C^m$ regarded as a real vector space equipped
with the inner product $\langle u,v\rangle:=u^\plus v+v^\plus u$.
Here we have regarded elements of $\bb C^m$ as column vectors.  On
$\mathcal{R}$ we also introduce the symplectic form
$\omega(u,v):= \langle iu, v \rangle= i(v^\plus u- u^\plus v)$.
Let $\mathfrak{R}$ be the real $*$-algebra of endomorphisms of
$\mathcal{R}$; the elements $\varphi\in\mathfrak{R}$ have the form
$\varphi v =U_\varphi v+V_\varphi \bar v$, for some $m\times m$
complex matrices $U_\varphi$ and $V_\varphi$.

For $\varphi\in\mf R$, we denote by $\varphi^*$ the adjoint of
$\varphi$ with respect to $\langle\cdot,\cdot\rangle$; by direct
computation, $U_{\varphi^*}=U_{\varphi}^\plus$ and
$V_{\varphi^*}=V_{\varphi}^\intercal$. We denote by
$\mathrm{Sp}(\mathcal{R})$ the group of endomorphisms of $\mathcal{R}$
preserving the symplectic form $\omega$, which is isomorphic to the
real symplectic group $\mathrm{Sp}(2m,\bb R)$. By direct computation,
$\sigma \in \mathrm{Sp}(\mathcal{R})$ if and only if
$\sigma^* i \sigma = i$, which is equivalent to
$U_\sigma^\plus U_\sigma-V_\sigma^\intercal \upbar{V}_\sigma=1$ and
$U_\sigma^\plus V_\sigma-V_\sigma^\intercal \upbar{U}_\sigma=0$.

We also introduce the complex $2m$-dimensional Euclidean space
$\mathcal{C}$ as the space $\mc R^2$ equipped with the inner product
$\langle\langle \binom{u_1}{u_2} , \binom{v_1}{v_2}\rangle\rangle:=
\binom{u_1}{u_2}^\plus \binom{v_1}{v_2}$, the standard Euclidean
product of $\bb C^m\times\bb C^m$, and the symplectic form
$\Omega\big( \binom{u_1}{u_2} ,
\binom{v_1}{v_2}\big):=\binom{u_1}{u_2}^\plus I \binom{v_1}{v_2}$,
where $I$ is the unitary involution of $\mathcal{C}$ given by
$I\binom{u}{v}=\binom{-u}{v}$, or in block matrix form
\begin{equation}
  \label{eq:I}
  I =
  \begin{pmatrix}
    -1 & 0 \\
    0 & 1
  \end{pmatrix}.
\end{equation}
We also let $K$ be the unitary involution of $\mathcal{C}$ given by
$K\binom{u}{v}=\binom{v}{u}$, or in block matrix form
\begin{equation}
  \label{defK}
  K
  =
  \begin{pmatrix}
    0 & 1 \\
    1 & 0
  \end{pmatrix}.
\end{equation}

Note that if $u,v\in \mc R$ then
$\langle u,v\rangle = \langle\langle \binom{u}{\upbar{u}} ,
\binom{v}{\upbar{v}}\rangle\rangle$ and
$ \omega(u,v) = i \, \Omega\big( \binom{u}{\upbar{u}} ,
\binom{v}{\upbar{v}}\big)$.  For $\varphi\in\mf R$ we define the
endomorphism $\mc F_\varphi$ of $\mc C$ given by the block matrix
\begin{equation}
  \label{bls}
  \mc F_\varphi =
       \begin{pmatrix}
         U_\varphi & V_\varphi \\
         \upbar{V}_\varphi & \upbar{U}_\varphi
       \end{pmatrix}.
\end{equation}

In particular,
$\mc F_\varphi \tbinom{v}{\upbar{v}} = \tbinom{\varphi v
}{\upbar{\varphi v}}$. Moreover, $\mc F_{\varphi^*}=\mc F_\varphi^*$,
where $\mc F_\varphi^*$ is the adjoint of
$\mc F_\varphi$ with respect to
$\langle\langle\cdot,\cdot\rangle\rangle$.
Finally, $\sigma\in \mathrm{Sp}(\mathcal{R})$ if and only if
$\mc F_\sigma$ is $\Omega$-symplectic.

The space $\mathcal{C}$ can be canonically decomposed as
\begin{equation}
  \label{dC}
  \mathcal{C} = \big\{ \tbinom{v}{\upbar{v}},\:  v\in\mc{R} \big\}
  \oplus \big\{ \tbinom{-v}{\upbar{v}},\: v\in\mc{R} \big\} 
  \simeq \mathcal{R} \oplus I \mathcal{R}.
\end{equation}
Letting $\mathfrak{C}$ be the $C^*$-algebra of endomorphisms of
$\mathcal{C}$, it can be correspondingly canonically decomposed as
$\mathfrak{C}\simeq\mathcal{F}_{\mathfrak{R}}\oplus
I\mathcal{F}_{\mathfrak{R}}$.  Accordingly, a linear operator
$\mathcal{M}\in\mathfrak{C}$ is decomposed as
$\mathcal{M}=\mathcal{F}_{M_1}+I \mathcal{F}_{M_2}$ with
$M_1,M_2\in\mathfrak{R}$.

As next discussed, positive elements in $\mathfrak{R}$ can be put in a
canonical form by transformations in $\mathrm{Sp}(\mathcal{R})$.

\begin{lemma}\label{lem:i-iv}
  Let $\varphi=\varphi^*$ be in $\mathfrak{R}$.
  \begin{enumerate}[(i)]
  \item If $\varphi>0$ then there exist
    $\sigma\in\mathrm{Sp}(\mathcal{R})$ and a real diagonal $m\times m$
    matrix $D>0$ such that
    \begin{equation}
      \label{sdiag}
      \varphi = \sigma^*D\sigma.
    \end{equation}
  \item For each $\alpha\in\bb R$ the condition
    $\mathcal{F}_\varphi-\alpha I\geq0$, respectively
    $\mathcal{F}_\varphi-\alpha I>0$, is equivalent to
    $\mathcal{F}_\varphi+\alpha I\geq0$, respectively
    $\mathcal{F}_\varphi+\alpha I >0$.
  \item If $\mathcal{F}_\varphi-\alpha I\geq0$ for some
    $\alpha>0$ then $\varphi>0$.
  \item Let $\alpha>0$ and $\varphi$ be such that
    $\mathcal{F}_\varphi-\alpha I\geq0$, and let $\sigma$ and $D$
    be as in \eqref{sdiag}. Then $D\ge \alpha$ and
    $\varphi -\alpha\, \sigma^*\sigma \ge 0$. Furthermore, the strict
    inequality $\mathcal{F}_\varphi-\alpha I > 0$ implies $D>\alpha$
    and $\varphi -\alpha \, \sigma^*\sigma > 0$.
  \end{enumerate}
\end{lemma}

In the sequel, a pair $(\sigma,D)$ for which \eqref{sdiag} holds will
be referred to as a \emph{symplectic diagonalization} of $\varphi$.
Furthermore, if $D$ has diagonal entries $d_1,\dots,d_m$, we set
$d:=(d_1,\dots,d_m)\in (0,\infty)^m$.

\begin{proof}$~$\hfill\break
  \smallskip\noindent
  \emph{(i)} Let $\chi\colon\bb R^{2m}\to\mathcal{R}$ be the
  isometry $\chi\binom{x}{y}=\frac{1}{\sqrt{2}}(x+iy)$,
  $x,y\in\bb R^m$, which pulls back $\omega$ to the canonical
  symplectic form on $\bb R^{2m}$. By applying Williamson's
  theorem \cite[App.~6]{arnold} to the real symmetric positive
  matrix $\chi^{-1}\varphi\chi$, we get $S\in\mathrm{Sp}(2m,\bb R)$
  and a real diagonal $m\times m$ matrix $D>0$ such that
  \eqref{sdiag} holds with
  $\sigma:=\chi S\chi^{-1}\in\mathrm{Sp}(\mathcal{R})$.

  \smallskip\noindent
  \emph{(ii)} Recalling \eqref{eq:I} and \eqref{defK}, we have
  $KIK=-I$ and $K \mc F_\varphi K = \upbar{\mc F}_\varphi$, so
  $\mc F_\varphi - \alpha I \ge 0$ is equivalent to
  $K(\mc F_\varphi - \alpha I)K = \upbar{\mc F}_\varphi + \alpha I \ge 0$,
  which is equivalent to $\mc F_\varphi + \alpha I \ge 0$ by
  taking complex conjugates. The same holds for strict
  inequalities.

  \smallskip\noindent
  \emph{(iii)} By \emph{(ii)}, $\mathcal{F}_\varphi\pm\alpha I\ge 0$,
  whence $\varphi \ge 0$. If $v \neq 0$ lies in $\ker\varphi$,
  then $\mc F_\varphi \binom{v}{\upbar{v}}=0$ and for any
  $\lambda>0$,
  \begin{equation*}
    \big\langle \big\langle
    \tbinom{(1-\lambda) v}{(1+\lambda)\upbar{v}} ,
    (\mathcal{F}_\varphi-\alpha I)
    \tbinom{(1-\lambda)v}{(1+\lambda)\upbar{v}}
    \big\rangle\big\rangle
    = \lambda^2 \big\langle\big\langle \tbinom{v}{-\upbar{v}} ,
    \mc F_\varphi \tbinom{v}{-\upbar{v}} \big\rangle\big\rangle
    - 2\lambda \alpha\, \langle v,v\rangle,
  \end{equation*}
  which becomes strictly negative for $\lambda$ small enough,
  a contradiction.

  \smallskip\noindent \emph{(iv)} By \emph{(i)} and \emph{(iii)},
  \eqref{sdiag} holds with $\sigma\in\mathrm{Sp}(\mathcal{R})$ and
  $D>0$. Since $\mathcal{F}_{\sigma^*}I \mathcal{F}_{\sigma}=I$, we
  have
  $\mc F_{\sigma^*}^{-1}(\mc F_\varphi-\alpha I)\mc F_\sigma^{-1} =
  \mathrm{diag}(D-\alpha, D+\alpha) \ge 0$, whence $D \ge \alpha$ and
  $\varphi -\alpha\, \sigma^*\sigma=\sigma^*(D-\alpha)\sigma \ge 0$.
  The same argument yields the strict inequalities.
\end{proof}

\subsection*{CCR and bosonic Gaussian states}

While the present construction depends only on the Canonical
Commutation Relationships (CCR), it will be convenient to realize them
in the Hilbert space in which the bosonic number operators are
diagonal; we refer to \cite{BR2} for the general abstract
setting. We set $\mathfrak{h}:=\boldsymbol{\ell}_2(\bb Z_+^m;\bb C)$,
denote by $(\cdot,\cdot)_{\mf h}$ the canonical inner product in
$\mf h$, and let $\{\mathfrak{e}_k\}_{k\in\bb Z_+^m}$ be its canonical
orthonormal basis, whose linear span is denoted by $\mathfrak{h}_0$.
Given a densely defined, possibly unbounded, operator $f$ on
$\mathfrak{h}$, we denote by $f^*$ its adjoint. Let
$\mathcal{B}(\mathfrak h)$ be the $W^*$-algebra of bounded operators
on $\mathfrak{h}$, with operator norm $\|\cdot\|$, and let
$\mc K(\mf h)\subset \mc B(\mf h)$ be the $C^*$-algebra of compact
operators on $\mathfrak{h}$. By definition, a \emph{normal state} is a
positive element in the predual of $\mathcal{B}(\mathfrak h)$ with
unit norm. Since normal states are represented by positive trace-class
operators on $\mf h$ with unit trace, in the sequel we identify normal
states with such operators; equivalently, they are positive elements
in the dual of $\mc K(\mf h)$ with unit norm, i.e.\ states on the
$C^*$-algebra $\mc K(\mf h)$.

The bosonic number operators $n_j$ and the annihilation and
creation operators $a_j, a_j^*$, $j=1,\dots,m$, are the
closures of the operators defined on $\mathfrak{h}_0$ by
$n_j \mathfrak{e}_k=k_j \mathfrak{e}_k$ and
\begin{equation}\label{eq:aastar}
  a_j \mathfrak{e}_k =
  \sqrt{k_j} \: \mathfrak{e}_{k-e_j},
  \qquad a_j^* \mathfrak{e}_k = \sqrt{k_j+1}\: \mathfrak{e}_{k+e_j},
\end{equation}
where $e_j\in \bb Z_+^m$ has coordinates
$(e_j)_{j'} := \delta_{j,j'}$ and $a_j \mathfrak{e}_k=0$ when
$k_j=0$. The operators $n_j$ are self-adjoint and pairwise
commuting, while $a_j, a_j^*$ are mutually adjoint and satisfy
$a_j^*a_j=n_j$, $a_ja_j^*=n_j+1$.
To simplify the notation, we regard $a$ and $a^*$ as 
column vectors with entries $a_1,\dots,a_m$ and $a^*_1,\dots,a^*_m$,
respectively.
According to the notation for matrices introduced before
$\binom{a}{a^*}^\plus=((a^*)^\intercal,a^\intercal)$, recalling $I$
has been defined in \eqref{eq:I}, the CCR can then be written in
matrix notation as  
\begin{equation}\label{eq:CCR}
  \big[ \tbinom{a}{a^*}, {\tbinom{a}{a^*}}^\plus \big] =-I,
\end{equation}
where we understand the action on $\mathfrak{h}_0$.

For $v\in\mc R$ we recall that the Weyl operator $W(v)$ is the
unitary operator on $\mathfrak{h}$ defined by
\begin{align}\label{eq:We}
  W(v)
  =\exp\big\{v^\intercal a^*-{v}^\plus a\big\}
  =e^{\Omega\big(\binom{v}{\upbar{v}},\binom{a}{a^*}\big)}
\end{align}
where, with a slight abuse of notation, we have extended the action of
$\Omega$ to column vectors of operators.
Note indeed that $i\big(v^\intercal a^*-{v}^\plus a\big)$ is
essentially self-adjoint on $\mathfrak h_0$ and therefore $W(v)$ is
defined by functional calculus. 
We also recall that the linear span of $\{W(v)\}_{v\in \mc R}$ is
dense in $\mc B(\mf h)$ and the coherent states are given
by $|v\rangle=W(v)\mathfrak{e}_0$. 
Finally, the CCR in the exponential form are written as
\begin{align}\label{eq:CCRE}
  W(u)W(v)=
  e^{-\frac{i}2 \omega(u,v)}
  W(u+v),
  \qquad
  u,v\in\mc R.
\end{align}

The following statement, proven in \cite{Pa}, is the non-commutative
counterpart to the characterization of Gaussian measures in terms of
their Fourier transforms.

\begin{proposition}
  \label{pro:bGs}
  Fix $\mu\in \mc R$ and $C=C^*\in\mathfrak{R}$ satisfying
  $\mc F_C -\frac 12 I \geq0$.  Then there exists a unique normal
  state $\varrho$ such that for any $v\in\mc R$
  \begin{equation}\label{eq:bGs}
    \varrho\big(W(v) \big)= \tr\big( \varrho \, W(v)\big)
    =\exp\big\{ 
    -i \omega(\mu,v)
    - \tfrac{1}{2} \langle v,C v  \rangle
     \big\}.
  \end{equation}
\end{proposition}

By definition, the \emph{bosonic Gaussian state} with parameters $\mu$
and $C$ is the normal state $\varrho$ satisfying \eqref{eq:bGs}.
 
As we next briefly discuss, the condition
$\mc F_C-\frac{1}{2}I \geq0$, that does not appear natural from
the standpoint of classical Gaussian probabilities, is due to 
Heisenberg's uncertainty principle.  By Lemma~\ref{lem:i-iv}, we can
assume $\langle v,C v \rangle =\langle v,D v \rangle$ with $D$
diagonal, the condition $\mc F_C-\frac{1}{2}I \geq0$ can then be
restated as $D\geq\frac{1}{2}$. Introduce now the position and
momentum operators by $q_j=\frac{1}{2}(a_j+a_j^*)$ and
$p_j=\frac{1}{2 i}(a_j-a_j^*)$, $j=1,\dots,m$.  Then
$\tr(\varrho q_j)=\re\mu_j$, $\tr(\varrho p_j)=\im\mu_j$ and set
$\Delta q_j=q_j-\re\mu_j$, $\Delta p_j=p_j-\im\mu_j$.  By direct
computation, 
\begin{align*}
  &\tr\big(\varrho\big[(\Delta q_j)^2+(\Delta p_j)^2\big]\big)\\
  &\qquad=\frac{1}{2} \tr\big( \varrho
    \big[ (a_j^*-\upbar{\mu}_j) (a_j-\mu_j)
    +(a_j-\mu_j)(a_j^*-\upbar{\mu}_j)\big] \big)
  =d_j\geq\frac{1}{2},
\end{align*}
which is the standard form of Heisenberg's uncertainty principle
in the present dimensionless variables. 

If the strict inequality $\mc F_C-\frac 12 I>0$ holds, then the state
$\varrho$ is faithful and it can be represented as $\varrho=e^{-h}/Z$,
where $Z$ is the normalization constant and the Hamiltonian $h$ is a
positive quadratic form on $a, a^*$.  Indeed, by Lemma~\ref{lem:i-iv},
there exists $\sigma \in\mathrm{Sp}(\mathcal{R})$ and a $m\times m$
diagonal matrix $D> 1/2$ such that
$\langle v,C v \rangle =\langle \sigma v ,D \sigma v \rangle$.  With
the abuse of notation introduced in \eqref{eq:We}, the Hamiltonian $h$
is then given by
\begin{align}\label{ham}
  h
  =\frac{1}{2} \, \Big\langle\Big\langle 
  \begin{pmatrix}
    a-\mu \\
    a^*-\upbar\mu
  \end{pmatrix}, \,
  \mc F_\sigma^*
  \begin{pmatrix}
    \Lambda & 0\\
    0 & \Lambda
  \end{pmatrix}
        \mc F_\sigma
  \begin{pmatrix}
    a -\mu\\
    a^*-\upbar\mu
  \end{pmatrix}
  \Big\rangle\Big\rangle,
  \quad \Lambda:=\log\frac{D+\frac12}{D-\frac12},
\end{align}
that is essentially self-adjoint on $\mathfrak{h}_0$.

Given the bosonic Gaussian state $\varrho$ and $s\in[0,1]$, the Hilbert
space ${L}^2_s(\mathfrak{h},\varrho)$ is defined by completing and possibly quotienting 
$\mc B(\mathfrak{h})$, equivalently $\mathcal{K}(\mathfrak{h})$, with respect to the inner product defined by
\begin{align}
  \label{eq:hi}
  \langle f,g \rangle_{\varrho,s}
  :=\tr(\varrho^sf^*\varrho^{1-s}g).
\end{align}
We denote by $\|\cdot\|_{\varrho,s}$ the corresponding norm.  In
fact, we here consider these spaces mostly  for $s\in\{0,1\}$.
In particular, the case $s=1$ corresponds to the GNS inner product
induced by $\varrho$, sometimes the case $s=0$ is instead referred to
as anti-GNS.

\subsection*{Classical phase space and Gaussian probabilities}

For the present purposes, it is convenient to describe the classical
phase space of $m$ degrees of freedom by using complex notation.
We thus regard $\mc R$ as the phase space and use
$z,\upbar z$ as variables on $\mc{R}$.  
The canonical Poisson bracket is
\begin{equation}\label{eq:Poi}
  \big\{\classic{f}, \classic{g}\big\}
  =\frac 1i
  \binom{ \partial_z \classic f}{\partial_{\upbar z} \classic f}^\intercal
    \begin{pmatrix}
    0& 1\\
    -1 & 0
  \end{pmatrix}
  \binom{ \partial_z  \classic g}{\partial_{\upbar z}  \classic g},
\end{equation}
where $\classic{f},\classic{g}\colon \mc{R} \to \bb C$ are smooth
functions and we have regarded $\partial_z \classic{f}$ and
$\partial_{\bar z} \classic{f}$ as column vectors with
entries $\partial_{z_j} \classic{f}$ and $\partial_{\upbar z_j}
\classic{f}$, respectively.
In particular, the classical counterpart to the CCR \eqref{eq:CCR} is
\begin{equation}\label{eq:CCCR}
  \Big\{ \binom{z}{\upbar z}, {\binom{z}{\upbar z}}^\intercal \Big\} =
  \frac 1i
   \begin{pmatrix}
    0& 1\\
    -1 & 0
  \end{pmatrix}
\end{equation}

In analogy with \eqref{eq:We}, for $v\in \mc R$, let
$\classic{W}(v) \colon \mc{R} \to \bb C$ be the bounded function
defined by
\begin{equation}
  \label{Wdritto}
  \big(\classic{W}(v)\big) (z):=
  \exp\{ v^\intercal \upbar{z} - {v}^\plus z\big\}
  =\exp\{ -i\, \omega( v,z) \}.  
\end{equation}
Since probability measures are uniquely characterized by their Fourier
transform, given $\mu\in\mathcal{R}$ and
$\classic{C}=\classic{C}^* \in\mathfrak{R}$ satisfying
$\classic{C}\ge 0$, there exists a unique probability measure $\sfrho$
on $\mc R$ such that for any $v\in\mc R$
\begin{align}\label{eq:gz}
  \int \!d\sfrho \, \classic{W}(v)  
  =\exp\big\{
  - i\, \omega (v,\mu)
  -\tfrac{1}{2} \langle v,  \classic{C}v \rangle
  \big\},
\end{align}
The probability measure $\sfrho$ will be referred to as the
\emph{Gaussian probability} with parameters ${\mu}$ and $\classic C$.
To relate \eqref{eq:gz} to the standard definition in terms of mean
and covariance, $\mu$ is the mean under $\sfrho$ of $z$
while, recalling the block structure \eqref{bls},
\begin{align*}
  \int\! \sfrho(dz)\,
  (z_\ell-\mu_\ell)\, (\upbar z_j-\upbar\mu_j) 
  &=\big(U_{\classic C}\big)_{\ell j},\\
    \int\! \sfrho(dz)\,
  (z_j-\mu_j) (z_\ell-\mu_\ell)
  &=- \big(V_\classic{C}\big)_{j\ell}.
\end{align*}

We denote by $\classic{L}^2(\mc R,\sfrho)$ the complex Hilbert space of square
integrable functions with respect to $\sfrho$; the corresponding inner
product is denoted by $\langle\cdot,\cdot \rangle_\sfrho$ and the norm
by $\|\cdot\|_\sfrho$.

\subsection*{Normal and anti-normal order maps}
We fix hereafter a bosonic Gaussian state $\varrho$ with parameters
$\mu$ and $C$.  We are going to define the normal and anti-normal order
maps by performing a Bogoljubov transformation adapted to the state
$\varrho$.

Since the parameter $C$ of $\varrho$ satisfies
$\mc F_C-\frac{1}{2} I \geq0$, by Lemma~\ref{lem:i-iv}.(iii), $C>0$
and there exist $\sigma\in\mathrm{Sp}(\mathcal{R})$ and a real
diagonal $m\times m$ matrix $D\geq\frac{1}{2}$ which symplectically
diagonalize $C$,
\begin{align}\label{eq:sd}
  C =\sigma^* D \sigma.
\end{align}
We then introduce the operators $b_j, b_j^*$, $j=1,\dots,m$ as the
closure of the operators defined on $\mathfrak{h}_0$ by
\begin{align}\label{bog}
  \begin{pmatrix}
    b \\
    b^*
  \end{pmatrix}
  := \mc F_\sigma
  \begin{pmatrix}
    a -\mu\\
    a^*-\upbar\mu
  \end{pmatrix}.
\end{align}
We note that the adjoint of $b_j$ defined on $\mathfrak h_0$ as the
first entry of \eqref{bog} is indeed the closure of $b_j^*$ defined as
the second entry of \eqref{bog}.  Since
$\sigma\in\mathrm{Sp}(\mathcal{R})$ then $b, b^*$ also satisfy the CCR
\eqref{eq:CCR}.  In the case $\mc F_C -\frac 12 I>0$, the above
transformation is in fact the Bogoljubov transformation that
diagonalizes the quadratic Hamiltonian in \eqref{ham}.

Analogously, we introduce new variables $w_j, \upbar{w}_j$,
$j=1,\dots,m$ on the phase space $\mc{R}$ by
\begin{align}\label{eq:w}
  \begin{pmatrix}
    w \\
    \upbar{w}
  \end{pmatrix}
  := \mc F_\sigma
  \begin{pmatrix}
    z -\mu\\
    \upbar{z}-\upbar\mu
  \end{pmatrix}.
\end{align}
Since $\sigma$ is symplectic, the variables $w, \upbar{w}$ also satisfy
the classical CCR \eqref{eq:CCCR}.

Let ${A}_0$ be the unital $*$-algebra generated by the
operators $a_j, a_j^*$, $j=1,\dots,m$ in which we understand that
the elements of ${A}_0$ are densely defined on
$\mathfrak{h}_0$.  Since $\sigma$ is invertible, ${A}_0$ coincides
with the algebra generated by $b_j, b_j^*$, $j=1,\dots,m$.
Analogously, let $\classic{A}_0:=\bb C[z,\upbar z]$ be the commutative unital
$*$-algebra of polynomials in $z,\upbar z$ or, equivalently, in $w, \upbar w$.

\begin{definition}\label{de:fi}
  The \emph{normal/anti-normal order maps} are the bijective linear maps
  $\Phi_\pm\colon {A}_0\to \classic{A}_0$ defined by
  \begin{align*}
    \Phi_+((b^*)^k b^h)=\Phi_-(b^h (b^*)^k)=w^h\upbar w^k,\qquad
    h,k\in\bb Z_+^m. 
  \end{align*}
  We denote their inverses by $\Psi_\pm\colon  \classic{A}_0\to{A}_0$.
\end{definition}

Let $\sfrho$ be a Gaussian probability on $\mc{R}$.  Since we can
regard $\classic{A}_0$ as a dense subset of
$\classic{L}^2(\mc{R},\sfrho)$, the maps $\Psi_\pm$ are densely
defined on $\classic{L}^2(\mc{R},\sfrho)$.  The following lemma
provides the analogous statement for the maps $\Phi_\pm$.
We refer to \cite{Pa} and \cite[Lemmata~5.2~and~5.6]{Be:DS:Po} for
its proof.

\begin{lemma}\label{lem:ide}
  The set ${A}_0$ can be identified with a dense subset of
  ${L}_s^2(\mf{h},\varrho)$, $s\in\{0,1\}$.
\end{lemma}

\subsection*{Hermite polynomials and their non-commutative
  counterpart} 

Fix a Gaus\-sian probability $\sfrho$ with parameters $\mu$ and
$\classic{C}$.  Let $(\sigma,\classic{D})$ be a symplectic
diagonalization of $\classic{C}$ and $w,\upbar{w}$ as defined in
\eqref{eq:w}.  An orthogonal basis of
$\classic{L}^2(\mathcal{R},\sfrho)$ is given by the family of Hermite
polynomials
\begin{equation}\label{eq:HC}
  \classic{e}_{h,k}
  :=\sum_{\ell\in\bb Z_+^m} (-1)^{|\ell|} \ell!
  \binom{h}{\ell} \binom{k}{\ell}
  \classic{d}^\ell w^{h-\ell} \upbar w^{k-\ell},
  \qquad h,k\in\bb Z_+^m,
\end{equation}
where the entries of $\classic{d}\in (0,+\infty)^m$ are the diagonal
entries of the matrix $\classic{D}$.  The corresponding normalization
is
\begin{equation}\label{eq:b}
  \|\classic{e}_{h,k}\|_{\sfrho}^2 = h! k! \, \classic{d}^{h+k}.
\end{equation}
If $\classic{C}$ is degenerate, in the above formulae we understand
$\classic{d}_j^{\ell_j}=1$ when $\classic{d}_j=0$ and $\ell_j=0$ while
$\classic{d}_j^{\ell_j}=0$ when $\classic{d}_j=0$ and $\ell_j>0$.

Likewise, fix a bosonic Gaussian state $\varrho$ with parameters $\mu$
and $C$.  Let $(\sigma,D)$ be a symplectic diagonalization of $C$ and
$b, b^*$ as defined in \eqref{bog}.
As follows from Lemma~\ref{lem:ide} and e.g.\ \cite[\S5]{Be:DS:Po},
letting $d\in (0,+\infty)^m$ have entries given by the diagonal
entries of the matrix $D$, an orthogonal basis of
$L_s^2(\mathfrak{h},\varrho)$, $s\in\{0,1\}$, is given by the family
of non-commutative Hermite polynomials
\begin{align}\label{eq:ehk}
  \begin{split}
   e_{h,k}
    &:= \sum_{\ell\in\bb Z_+^m} (-1)^{|\ell|} \ell! \binom{h}{\ell}
    \binom{k}{\ell} (d-\tfrac12)^\ell (b^*)^{k-\ell} b^{h-\ell}\\ 
    &\phantom{:}=\sum_{\ell\in\bb Z_+^m} (-1)^{|\ell|} \ell!
    \binom{h}{\ell} \binom{k}{\ell} (d+\tfrac12)^\ell b^{h-\ell}(b^*)^{k-\ell}
  \end{split}
      \qquad\qquad
      h,k\in\bb Z_+^m,
\end{align}
which have been written in normal order on the first line
and in anti-normal order on the second line.
The corresponding normalizations are
\begin{align}\label{eq:a}
  \begin{split}
      &\|e_{h,k}\|_{\varrho,1}^2
      =h!k! \big(d-\tfrac{1}{2}\big)^h \big(d+\tfrac{1}{2}\big)^k\\
      &\|e_{h,k}\|_{\varrho,0}^2
      =h!k! \big(d+\tfrac{1}{2}\big)^h \big(d-\tfrac{1}{2}\big)^k.
    \end{split}
        \qquad\qquad h,k\in\bb Z_+^m.
\end{align}
We warn the reader that in \cite[Eq.~(5.7)]{Be:DS:Po} the indices $h$
and $k$ are exchanged and the norm is computed in
${L}^2_0(\mathfrak{h},\varrho)$.
  
\subsection*{Normal and anti-normal order  maps as contractions}

We next present the main result of the present section. It states in
particular that the normal order map is a contraction from the Hilbert
space of observables, defined by the GNS inner product induced by the
bosonic Gaussian state $\varrho$, to the space of square integrable
functions on the phase space with respect to a suitable Gaussian
probability.

\begin{theorem}\label{teo:ga}
  Let $\varrho$ be the bosonic Gaussian state with parameters
  ${\mu}$ and $C$ and $(\sigma,D)$ be a symplectic diagonalization of
  $C$ as in \eqref{eq:sd}. 
  \begin{enumerate}[(i)]
  \item
    Set $\classic{C}_+:=C-\frac{1}{2}\sigma^* \sigma$ and let
    $\sfrho_+$ be the Gaussian probability on $\mc{R}$ with parameters
    ${\mu}$ and $\classic{C}_+$.  Then the map $\Phi_+$ extends to a
    contraction from ${L}^2_1(\mathfrak{h},\varrho)$ to
    $\classic{L}^2(\mc{R},\sfrho_+)$, denoted by $\Phi$.
  \item
    Set $\classic{C}_-:=C+\frac{1}{2}\sigma^*\sigma$ and 
    let $\sfrho_-$ be the Gaussian probability on $\mc{R}$ with
    parameters ${\mu}$ and $\classic{C}_-$.
    Then the map $\Psi_-$ extends to a contraction from
    $\classic{L}^2(\mc{R},\sfrho_-)$ to
    ${L}^2_0(\mathfrak{h},\varrho)$, denoted by $\Psi$. 
  \end{enumerate}
\end{theorem}

We note that, as $\mc F_C-\frac 12 I\ge 0$, Lemma~\ref{lem:i-iv}.(iv)
yields $\classic{C}_+ \geq 0$. In view of the same condition,
Lemma~\ref{lem:i-iv}.(iii) provides $C>0$ which implies
$\classic{C}_- > 0$.

\begin{proof}[Proof of Theorem~\ref{teo:ga}]$~$\hfill\break
  \emph{(i)}
  We shall prove that the orthogonal basis $\{e_\alpha\}_{\alpha}$ of
  $L^2_1(\mathfrak{h},\varrho)$ given by the non-commutative Hermite
  polynomials \eqref{eq:ehk}, enjoys the following properties: for
  each $\alpha$ the vector $e_\alpha$ belongs to ${A}_0$, the system
  $\{\Phi_+ e_\alpha\}_{\alpha}$ is orthogonal in
  $\classic{L}^2(\mc{R},\sfrho_+)$, and
  $\|\Phi_+ e_\alpha \|^2_{\sfrho_+}\leq\|e_\alpha\|^2_{\varrho,1}$.
  
  The statement will then follow. Indeed, by writing $f\in{A}_0$ as
  \begin{align*}
    f=
    \sum_\alpha \frac{\langle e_\alpha,f\rangle_{\varrho,1}}{\langle
    e_\alpha,e_\alpha\rangle_{\varrho,1}}\, e_\alpha, 
  \end{align*}
  we deduce
  \begin{align*}
    \|\Phi_+ f\|^2_{\sfrho_+}
    =\sum_\alpha \frac{|\langle e_\alpha,f\rangle_{\varrho,1}|^2}{\langle
    e_\alpha,e_\alpha\rangle_{\varrho,1}} 
    \frac{\|\Phi_+ e_\alpha\|^2_{\sfrho_+}}{\| e_\alpha\|^2_{\varrho,1}}
    \leq\|f\|_{\varrho,1}^2.
  \end{align*}

  Let $\classic{e}_{+,h,k}$ be the family of Hermite polynomials, as
  defined in \eqref{eq:HC}, associated to the Gaussian probability
  $\sfrho_+$, so that $\classic{d}=d-\frac12$.  Then
  $\Phi_+ e_{h,k}=\classic{e}_{+,h,k}$.  Comparing \eqref{eq:a} with
  \eqref{eq:b} we conclude the proof of \emph{(i)}.

  \smallskip
  \noindent
  \emph{(ii)}
  We argue as in \emph{(i)} by starting with the orthogonal basis of
  Hermite polynomials in $\classic{L}^2(\mc{R},\sfrho_-)$.  Namely,
  the family $\classic{e}_{-,h,k}$ of Hermite polynomials in
  \eqref{eq:HC}, associated to the Gaussian probability $\sfrho_-$, so
  that $\classic{d}=d+\frac12$.  Since
  $\Psi_-\classic{e}_{-,h,k}=e_{h,k}$, we conclude again by comparing
  \eqref{eq:b} with \eqref{eq:a}.
\end{proof}

\section{Ornstein-Uhlenbeck semigroups and their invariant states} 
\label{sec:bos}

In this section we recall the construction of the bosonic
Ornstein-Uhlenbeck semigroup on the $W^*$-algebra of bounded operators
on $\mf h$ and the characterization of its invariant normal state
\cite{Ag:Fa:Po, CFL, Fa:Po1, Fa:Po, Gi:Po, Po}.
Both for the ease of presentation and for future reference, we premise
a brief discussion on the classical Ornstein-Uhlenbeck semigroups.
We also provide, in alternative to the references mentioned above, a
direct self-contained construction of the bosonic Ornstein-Uhlenbeck
semigroup as a strongly continuous semigroup on the $C^*$-algebra of
compact operators on $\mf h$.

\subsection*{Ornstein-Uhlenbeck semigroups on the classical phase
  space} 

Recall from the previous section that $\mc R$ denotes the classical
phase space with $m$ degrees of freedom and we use $z,\upbar z$ as
coordinates on $\mc R$.
For a smooth $\classic{f}\colon\mathcal{R}\to\bb C$, we let
$\ad_\classic{f}$ be the first order differential operator defined by
$\ad_\classic{f}\classic{g}:=\{\classic{f}, \classic{g}\}$ where the
Poisson bracket has been introduced in \eqref{eq:Poi}.  Accordingly,
$\ad_z:=(\ad_{z_j})_{j=1}^m$,
$\ad_{\upbar{z}}:=(\ad_{\upbar{z}_j})_{j=1}^m$ are regarded as
$m$-tuples of operators and we have extended
$\langle\langle\cdot,\cdot\rangle\rangle$, $\Omega(\cdot,\cdot)$ to
$2m$-tuples of operators.

Given $\classic{Q}, \classic{B}\in\mathfrak{R}$, with
$\classic{Q}=\classic{Q}^*\geq0$, the \emph{classical
  Ornstein-Uhlenbeck operator} is the second order differential
operator
\begin{equation}
  \label{eq:OU}
  \classic{L}:=
  \big\langle\big\langle \tbinom{\ad_z}{\ad_{\upbar z}} ,
  \mathcal{F}_\classic{Q} \tbinom{\ad_z}{\ad_{\upbar z}}
  \big\rangle\big\rangle
  - i \, \Omega\big( \tbinom{z}{\upbar{z}} , \mathcal{F}_\classic{B}
  \tbinom{\ad_z}{\ad_{\upbar z}}\big).
\end{equation}
The construction of the semigroup $(\classic{P}_t)_{t\ge 0}$ generated
by $\classic{L}$ is most conveniently realized by the Mehler formula
\begin{equation}
  \label{Mf}
  \big(\classic{P}_t \classic{f} \big) (z) =
  \int \!\sfrho_{t,z} (dw)\,  \classic{f}(w)
\end{equation}
where, recalling \eqref{eq:gz}, $\sfrho_{t,z}$ is the Gaussian
probability on $\mc{R}$ with parameters
\begin{equation}
  \label{mueC}
  \mu_{t,z}:= -i e^{t \classic{B}^*} i z,
  \qquad
  \classic{C}_t :=2
  \int_0^t\! ds\, e^{s \classic{B}^{*}}\classic{Q}\, e^{s \classic{B}}. 
\end{equation}
In particular, applying \eqref{Mf} to the function $\classic{W}(v)$ in
\eqref{Wdritto},
\begin{equation}
  \label{eq:2}
  \classic{P}_t\classic{W}(v)
  = e^{-\frac{1}{2}\langle v, \classic{C}_t v\rangle}
  \classic{W}\big(e^{t\classic{B}}v\big).
\end{equation}

We denote by $C_0(\mc{R};\bb C)$ the commutative $C^*$-algebra of the
continuous comp\-lex-valued functions on $\mc{R}$ vanishing at
infinity endowed with the uniform norm. Let $(1_j)_{j\in \bb N}$ be an
approximate identity in $C_0(\mc{R};\bb C)$; according to the standard
probabilistic terminology, a \emph{conservative Feller semigroup}
$(\classic{P}_t)_{t\ge 0}$ on $\mc{R}$ is a strongly continuous
contraction semigroup on $C_0(\mc{R};\bb C)$ such that for any
$t\ge 0$ the operator $\classic{P}_t$ is positive and
$\classic{P}_t 1_j$ converges to $1$ pointwise in $\mc{R}$ as
$j\to \infty$.  Denoting by $\sfrho\mapsto\sfrho \classic{P}_t$ the
adjoint action of $\classic{P}_t$ on the probabilities on
$\mathcal{R}$, a probability measure $\sfrho$ on $\mc{R}$ is invariant
for $(\classic{P}_t)_{t\ge 0}$ if and only if
$\sfrho \classic{P}_t=\sfrho$ for any $t\ge 0$.

The following statement, which in fact does not depend on the
symplectic structure of $\mc{R}$, characterizes the classical 
Ornstein-Uhlenbeck semigroup and its invariant probability.
We refer to \cite{LMP,MPP} and references therein for the proof.

\begin{theorem}
\label{pro:OUC}
  $~$
  \begin{enumerate}[(i)]
  \item  Equation \eqref{Mf} defines a conservative Feller
    semigroup $(\classic{P}_t)_{t\ge 0}$ on $\mc{R}$.
  \item The generator of $(\classic{P}_t\big)_{t\geq0}$ is the closure of the
    operator $\classic{L}$ in \eqref{eq:OU} regarded as defined on smooth
    functions with compact support.
  \item  Assume
    $\Spec(\classic{B})\subset\{\lambda\colon\re\lambda<0\}$ and set 
    \begin{align}\label{eq:cov}
      \classic{C}
      :=2\int_0^\infty\! dt\, e^{t \classic{B}^{*}}\classic{Q}e^{t\classic{B}}. 
    \end{align}
    The Gaussian probability $\sfrho$ with parameters $0$ and
    $\classic{C}$ is the unique invariant probability for
    $(\classic{P}_t)_{t\geq0}$. 
  \item
    If, furthermore, the kernel of $\classic{Q}$ does not contain
    any invariant subspace of $\classic{B}$, then $\sfrho$ has full
    support.
  \end{enumerate}
\end{theorem}

By considering $C_0(\mc{R};\bb C)$ as a dense subset of the
commutative unital $W^*$-algebra $\classic{L}^\infty(\mc R)$, the semigroup
$(\classic{P}_t)_{t\ge 0}$ extends to a conservative Markov semigroup
on $\classic{L}^\infty(\mc R)$ that it is in fact characterized by the Mehler
formula \eqref{Mf} or \eqref{eq:2}. However, this extension is not
strongly continuous but only weakly* continuous.
Indeed, as discussed in \cite{LMP}, unless $\classic{B}=0$, the
Ornstein-Uhlenbeck semigroup fails to be strongly continuous even in
the space of bounded uniformly continuous functions.

Note that the integral in \eqref{eq:cov} is convergent in view of the
assumption on $\Spec(\classic{B})$.  Furthermore, the condition in
item (iv) is in fact equivalent to $\classic{C}_t>0$, $t>0$, and it is
clearly met when $\classic{Q}$ is strictly positive.  In terms of the
generator, it is equivalent to the hypo-ellipticity of
$\partial_t -\classic{L}$, see \cite{MPP} and references therein.

In contrast to what mentioned above, when the assumption in (iii) is
met, the semigroup $(\classic{P}_t)_{t\geq0}$ can be extended to a
strongly continuous contraction semigroup on
$\classic{L}^p(\mc{R},\sfrho)$, $p\in[1,\infty)$, that it is still
characterized by the Mehler formula \eqref{Mf}.  We refer to
\cite{MPP} for the corresponding analysis.

\subsection*{Bosonic Ornstein-Uhlenbeck semigroup}

Fix $H=H^*\in\mathfrak{R}$ and let $h$ be the operator on $\mf h$
defined by
$h:=\frac{1}{2}\big\langle\big\langle \binom{a}{a^*}, \mc F_H
\binom{a}{a^*} \big\rangle\big\rangle$, that is essentially
self-adjoint on $\mathfrak{h}_0$.  Fix also a finite collection
$\{\mc X_\alpha\}_\alpha\subset\mc C$ and set
$ \ell_\alpha:= \big\langle\big\langle\mc X_\alpha, \tbinom{a}{a^*}
\big\rangle\big\rangle$, that we consider as an operator on $\mf h$
densely defined on $\mf h_0$.  The operator $\ell_\alpha$ is in fact
the generic operator on $\mf h$ that is linear in $a, a^*$.  Motivated
by the Gorini-Kossakowski-Lindblad-Sudarshan structure theorem
\cite{GKS76,Lindblad76} and the analogy with the classical case, the
\emph{bosonic Ornstein-Uhlenbeck operator} acts on operators on
$\mf h$ as
\begin{equation}
  \label{eq:Lib}
    {L} :=i[h,\cdot]+\sum_{\alpha}
    \big([\ell_\alpha^*,\cdot\,] \ell_\alpha +
    \ell_\alpha^*[\,\cdot,\ell_\alpha]\big).
\end{equation}

In order to make the analogy with the classical case more transparent,  
we next write $L$ in a form analogous to \eqref{eq:OU}.
For $f\in A_0$ we denote by $\ad_f$ the operator defined by
$\ad_fg:=[f,g]$.  Accordingly,
$\ad_a:=(\ad_{a_j})_{j=1}^m$, $\ad_{a^*}:=(\ad_{a_j^*})_{j=1}^m$ are
regarded as $m$-column vectors of operators.
We also denote by $\si_f$ and $\de_f$ the operators of left and right
multiplication by $f$, respectively, i.e.\ $\si_fg:=fg$ and
$\de_fg:=gf$.
Recalling the decomposition of $\mathfrak{C}$ introduced below
\eqref{dC}, let $X_1,X_2\in\mathfrak{R}$ be such that
\begin{equation*}
  \sum_\alpha \langle\langle\mathcal{X}_\alpha,\,\cdot\,\rangle\rangle
  \, \mathcal{X}_\alpha  = \mathcal{F}_{X_1}+I\mathcal{F}_{X_2}
\end{equation*}
and set
\begin{equation}
  \label{eq:QB}
  Q:=X_1,
  \qquad\qquad
  B:=2X_2+iH.
\end{equation}
Then, by a direct computation, 
\begin{equation}\label{eq:L}
  L =- \big\langle\big\langle \tbinom{\ad_a}{\ad_{a^*}} ,
  \mathcal{F}_Q \tbinom{\ad_a}{\ad_{a^*}} \big\rangle\big\rangle
   - \tfrac12\, \Omega\big(\tbinom{\si_a}{\si_{a^*}} +
  \tbinom{\de_a}{\de_{a^*}} , \mathcal{F}_B \tbinom{\ad_a}{\ad_{a^*}}\big),
\end{equation}
that can be obtained from \eqref{eq:OU} by the informal rules
$\ad_z\mapsto -i\ad_a$,  $\ad_{\upbar z}\mapsto -i\ad_{a^*}$,
$z\mapsto \frac12 (\si_a +\de_a)$,
$\upbar z\mapsto \frac12 (\si_{a^*} +\de_{a^*})$.

Note that $Q,B\in\mf R$ are not arbitrary but satisfy $Q=Q^*$ and
\begin{equation}
  \label{eq:8}
  2 \mathcal{F}_Q + \tfrac12 (I\mathcal{F}_B+\mathcal{F}_{B^*} I) \ge 0.
\end{equation}
The first condition follows directly from the self-adjointness of
$\sum_\alpha\langle\langle\mathcal{X}_\alpha, \, \cdot\,
\rangle\rangle \mathcal{X}_\alpha$ while the second is deduced, as
$\mc F_{iH}= -iI\mc F_H$, from $H=H^*$ and
$\sum_\alpha\langle\langle\mathcal{X}_\alpha, \, \cdot\,
\rangle\rangle \mathcal{X}_\alpha \ge 0$.  Conversely, given $Q=Q^*$
and $B$ in $\mf R$ satisfying \eqref{eq:8}, we can find $H=H^*$ and a
collection $\{\mc X_\alpha\}_\alpha$ for which the operator $L$ in
\eqref{eq:L} can be written in the form \eqref{eq:Lib}.

The construction of the semigroup $(P_t)_{t\ge 0}$ generated by $L$
has been achieved, in the symmetric case, in \cite{CFL} by Dirichlet
form techniques, see also \cite{VW} for further developments.  For the
present general case, we start by the result of an informal
computation based on \eqref{eq:L} and the definition \eqref{eq:We} of
the Weyl operators,
\begin{equation}
  \label{PaW}
  {P}_t {W}({v}) =
  e^{-\frac 12 \langle v, C_t v\rangle} {W}\big(e^{t B}  {v}\big),
  \qquad
  C_t  := 2 \int_0^t\! ds\, e^{sB^* } Q e^{sB},
\end{equation}
that provides the non-commutative version of \eqref{eq:2}.
As discussed in \cite{Gi:Po, Po}, the bosonic Ornstein-Uhlenbeck
semigroup can be characterized by this identity.
We first introduce the relevant terminology. A \emph{conservative
  quantum Markov semigroup} $(P_t)_{t\ge 0}$ on $\mf h$ is a weakly*
continuous semigroup of completely positive, identity preserving,
weakly* continuous maps on the $W^*$-algebra $\mc B(\mf h)$. A normal
state $\varrho$ is invariant for $(P_t)_{t\ge 0}$ if and only if
$\varrho P_t =\varrho$ for any $t\ge 0$.
In the following statement, we collect the main results on semigroup
generation and invariant normal states, as deduced in
\cite{Ag:Fa:Po, Fa:Po1, Fa:Po, Gi:Po} relying on \cite{cf, Davies77}.

\begin{theorem}
  \label{t:Meh} $~$ 
  \begin{enumerate}[(i)]
  \item There exists a unique conservative quantum Markov semigroup
    $(P_t)_{t\ge 0}$ on $\mf h$ such that $P_t$ satisfies
    \eqref{PaW} for any $t\ge 0$ and $v\in \mc R$.
  \item Fix $f\in \mc B(\mf h)$ and $x,y\in\mf h_0$. Then the map
    $[0,\infty)\ni t \mapsto \big(x, (P_tf) y \big)_{\mf h}\in\bb C$ is
    differentiable and
    \begin{equation}\label{eq:ddt}
      \frac{d}{dt}
      \big(x, (P_tf) y \big)_{\mf h}
      = \big(L (P_tf) \big)\, (x,y)
    \end{equation}
     where
    \begin{equation*}
      \begin{split}
        \big(L f \big)\, (x,y) := & i \big( hx,fy\big)_{\mf h} -i \big(
        x,f h y\big)_{\mf h}
        \\
        & +\sum_{\alpha} \Big\{ 2 \big(\ell_\alpha x, f \ell_\alpha
        y\big)_{\mf h} -\big( x, f \ell_\alpha^*\ell_\alpha y
        \big)_{\mf h} -\big( \ell_\alpha^*\ell_\alpha x, f y
        \big)_{\mf h} \Big\}.
      \end{split}
    \end{equation*}
  \item Assume $\Spec(B)\subset\{\lambda\colon\re\lambda<0\}$ and set
    \begin{equation}
      \label{eq:12}
      C :=2\int_0^\infty\! dt\, e^{tB^*} Q e^{tB}.
    \end{equation}
    Then $\mc F_C -\tfrac12 I \ge 0$ and the bosonic Gaussian state
    with parameters $0$ and $C$ is the unique normal state invariant for
    $({P}_t)_{t\ge 0}$.
  \item If, furthermore, the kernel of $2\mathcal{F}_Q + \tfrac12
    (I\mathcal{F}_B+\mathcal{F}_{B^*} I)$ does not contain any
    invariant subspace of $B$, then the bosonic Gaussian state with
    parameters $0$ and $C$ is faithful.
  \end{enumerate}
\end{theorem}

As in the commutative case, the integral in \eqref{eq:12} is
convergent by the assumption on $\Spec(B)$. In the present setting,
items (iii) and (iv) can be deduced directly from \eqref{PaW}
and Proposition~\ref{pro:bGs}. Indeed, since
\begin{equation*}
  \mathcal{F}_C - \tfrac {1}{2} I =
  \int_0^\infty\! dt \, e^{t\mathcal{F}_{B^*}}
  \big( 2\mathcal{F}_Q  + \tfrac12
  (\mathcal{F}_{B^*}I+I\mathcal{F}_{B}) \big)
  e^{t\mathcal{F}_{B}},
\end{equation*}
the inequality \eqref{eq:8} yields $\mc F_C -\frac 12 I\ge 0$, while
invariance and uniqueness of $\varrho$ follow by letting
$t\to\infty$ in \eqref{PaW}.
Moreover, the condition in item (iv) is in fact equivalent to
$\mc F_C -\tfrac12 I > 0$, which is in turn equivalent to the
faithfulness of $\varrho$.
It is clearly met when
$\Span\{\mathcal{X}_\alpha\}_\alpha=\mathcal{C}$, corresponding to the
strict inequality in \eqref{eq:8}.
We finally refer to \cite{carbone fagnola, CFL} for conditions which imply the
Feller property of the bosonic Ornstein-Uhlenbeck semigroup, that is
$P_t \mc K(\mf h) \subset \mc K (\mf h)$ and when restricted to the
$C^*$-algebra $\mc K (\mf h)$ the semigroup $(P_t)_{t\ge 0}$ is
strongly continuous.
As we next show, this property holds in full generality for bosonic
Ornstein-Uhlenbeck semigroups.

\subsection*{Direct construction of the bosonic Ornstein-Uhlenbeck
  semigroup} 

We here provide, as an alternative to Theorem~\ref{t:Meh}.(i)-(ii), a
direct construction of the semigroup $(P_t)_{t\ge 0}$ as a strongly
continuous semigroup on the $C^*$-algebra of compact operators on
$\mf h$. In this respect, it is the non-commutative counterpart to the
construction of the Ornstein-Uhlenbeck semigroup as a Feller
semigroup, see Theorem~\ref{pro:OUC}.(i)-(ii).
We first introduce the relevant terminology.  Let $(1_j)_{j\in \bb N}$
be an approximate identity in $\mc K(\mf h)$ and $1\in \mc B(\mf h)$
be the identity operator on $\mf h$.  A \emph{conservative quantum
  Feller semigroup} $(P_t)_{t\ge 0}$ on $\mf h$ is a strongly
continuous contraction semigroup on $\mc K(\mf h)$ such that for any
$t\ge 0$ the operator ${P}_t$ is completely positive and
${P}_t 1_j\to1$ weakly* in $\mc B(\mf h)$ as $j\to \infty$.

Denote by $\mathcal{K}_\mathrm{c}(\mf h)$ the linear span of the rank
one operators\ $\{ (\mathfrak{e}_h,\cdot)_\mathfrak{h}\,
\mathfrak{e}_k\}_{ h,k\in\bb  Z_+^m}$, which is a dense subset of $\mc
K(\mf h)$ invariant by left  and right multiplication by $a, a^*$.
Recalling that $n_j$, $j=1,\dots,m$, are the bosonic number operators,
we define the norm $\vertiii{\cdot}$ on $\mathcal{K}_\mathrm{c}(\mf h)$ by
\begin{equation}
  \label{tn}
  \vertiii{f} := \|f\| + \sum_{j=1}^{m}
  \big( \| n_j^2 f \| + \| f n_j^2 \| \big)
\end{equation}
and denote by $\mathcal{K}_1(\mf h)$ the closure of
$\mathcal{K}_\mathrm{c}(\mf h)$ with respect to $\vertiii{\cdot}$,
identified with a dense subset of $\mc K(\mf h)$.

As we next state, the bosonic Ornstein-Uhlenbeck operator
\eqref{eq:Lib} is well defined for $f\in \mathcal{K}_1(\mf h)$.

\begin{lemma}
  \label{t:domL}
  If $f\in \mathcal{K}_1(\mf h)$ then $Lf$ is a compact operator on
  $\mf h$. Furthermore, there exists a constant $c$ depending only on
  $m$, $H$, and $\{\mc X_\alpha\}_{\alpha}$ such that for any
  $f\in \mathcal{K}_1(\mf h)$
  \begin{equation*}
    \| Lf \| \le c \,  \vertiii{f}.
  \end{equation*}
\end{lemma}

\begin{proof}
  As $Lf \in \mathcal{K}_\mathrm{c}(\mf h)$ when $f \in
  \mathcal{K}_\mathrm{c}(\mf h)$, it suffices to prove the stated
  inequality for $f\in \mathcal{K}_\mathrm{c}(\mf h)$.
  By using that $\|f^*\|=\|f\|$, direct computations yield
  \begin{equation}
    \label{eq:ba}
    \begin{split}
      &\|a_jf\|=\|\sqrt{n_j}f\|\le \|n_j f\|,
      \qquad \|a_j^*f\|=\|\sqrt{n_j+1}f\| \leq \|n_j f\|+\|f\|, \\
      &\|fa_j^*\|=\|f\sqrt{n_j}\| \le \|f n_j\|,
      \qquad\|fa_j\|=\|f\sqrt{n_j+1}\|\leq\|f{n_j}\|+\|f\|.
    \end{split}
  \end{equation}
  In view of \eqref{eq:Lib}, $Lf$ is a linear combination of terms of
  the form $a_ja_\ell f$, $a_j fa_\ell$, $fa_ja_\ell$ and similar
  terms with $a^*$ in place of one or both $a$'s, with coefficients
  depending on $m$, $H$ and $\{\mathcal{X}_\alpha\}_{\alpha}$.
  By applying twice the bounds \eqref{eq:ba},
  we reduce to estimating  $\|n_j f n_\ell \|$. 
  To conclude, we observe that applying the Hadamard three-lines
  theorem, see e.g.\ \cite[App.~to~\S~IX.4]{RS2}, to the analytic family
  $\{ 0\le \re z \le 1\} \ni z \mapsto n_j^{2z} f n_\ell^{2(1-z)}$ we can
  bound $\|n_j f n_\ell \|$ in terms of
  $\sum_{j=1}^m \big( \|n_j^2f\| + \|fn_j^2\|\big)$.
\end{proof}

\begin{theorem}
  \label{t:sg}
  Consider $L$ in \eqref{eq:Lib} as an operator on $\mc K(\mf h)$ with
  domain $\mc K_1(\mf h)$. Then its closure generates a conservative
  quantum Feller semigroup $(P_t)_{t\ge 0}$ on $\mf h$.
  Furthermore, $\mc K_1(\mf h)$ is left invariant by the semigroup,
  $P_t\mc K_1(\mf h) \subset \mc K_1(\mf h)$, $t\ge 0$.
\end{theorem}

Since the $C^*$-algebra $\mathcal{K}(\mathfrak{h})$ is weakly* dense
in the $W^*$-algebra $\mathcal{B}(\mf h)$, the Feller semigroup in the
above statement can be extended to a quantum Markov semigroup on
$\mathcal{B}(\mf h)$ which, in fact, coincides with the semigroup in
Theorem~\ref{t:Meh}. To this end it is enough to notice that
\eqref{eq:ddt}, which characterizes quantum Markov semigroups,
\cite{Ag:Fa:Po, Davies77}, is deduced from Theorem~\ref{t:sg} by the
Hille-Yoshida Theorem.

For $\varkappa\in\bb N$, let $\pi_\varkappa$ be the orthogonal
projector on the finite dimensional subspace
$\mf h_\varkappa:= \big\{ \mathfrak{e}_k\colon |k|\le
\varkappa\big\}$. Introduce the truncated creation and annihilation
operators as the finite rank operators
\begin{equation}\label{eq:ajk}
  a_{j,\varkappa} := a_j  \pi_\varkappa,
  \qquad
  a_{j,\varkappa}^* := \pi_\varkappa a_j^*
\end{equation}
that are mutually adjoint.
Let also $L_\varkappa$ be the bosonic Ornstein-Uhlenbeck operator
\eqref{eq:Lib} in which the creation and annihilation operators have
been replaced by their truncated versions.  Since $L_\varkappa$ is a
finite-rank operator on $\mc K(\mf h)$ in the
Gorini-Kossakowski-Lindblad-Sudarshan form, by the standard finite
dimensional theory, see e.g.\ \cite{AL, Fa}, it generates a conservative
quantum Feller semigroup denoted by $(P^\varkappa_t)_{t\ge 0}$.  The
two following lemmata provide the basic estimates to achieve the proof
of Theorem~\ref{t:sg}.

\begin{lemma}
  \label{t:lem1}
  There exists a constant $c$ depending only on $m$, $H$, and
  $\{\mc X_\alpha\}_{\alpha}$ such that for any $\varkappa\in \bb N$
  and $f\in \mathcal{K}_1(\mf h)$
  \begin{equation*}
    \|( L-L_\varkappa)f \| \le \frac{c}{\varkappa} \,  \vertiii{f}.
  \end{equation*}
\end{lemma}

\begin{proof}
  By the density of $\mathcal{K}_{\mathrm{c}}(\mathfrak{h})$ in
  $\mathcal{K}_1 (\mathfrak{h})$ and Lemma~\ref{t:domL}, it suffices
  to consider $f\in \mathcal{K}_{\mathrm{c}}(\mathfrak{h})$.
  By the spectral theorem,
  \begin{equation*}
    1-\pi_\varkappa
    \le \Big(\frac{1}{\varkappa}\sum_{j=1}^m n_j\Big)^2
    \le \frac{m}{\varkappa^2}\sum_{j=1}^m n_j^2,
  \end{equation*}
  so for any $g \in \mc K(\mf h)$,
  \begin{equation*}
    \|(1-\pi_\varkappa)g\|^2
    = \|g^*(1-\pi_\varkappa)g\|
    \le \frac{m}{\varkappa^2}\sum_{j=1}^m\|g^*n_j^2g\|
    = \frac{m}{\varkappa^2}\sum_{j=1}^m\|n_jg\|^2.
  \end{equation*}
  Hence
  \begin{equation*}
    \|(1-\pi_\varkappa)g\|
    \le \frac{\sqrt{m}}{\varkappa}\sum_{j=1}^m\|n_jg\|,
    \qquad
    \|g(1-\pi_\varkappa)\|
    \le \frac{\sqrt{m}}{\varkappa}\sum_{j=1}^m\|gn_j\|.
  \end{equation*}

  Note that
  $a_j - a_{j,\varkappa} = a_j(1-\pi_\varkappa) =
  (1-\pi_{\varkappa-1})a_j$ and
  $a_j^* - a_{j,\varkappa}^* = (1-\pi_\varkappa)a_j^* =
  a_j^*(1-\pi_{\varkappa-1})$. Expanding
  $(L-L_\varkappa)f$ yields a linear combination of terms of the form
  $a_{j'} (a_j - a_{j,\varkappa}) f$,
  $(a_j - a_{j,\varkappa}) a_{j',\varkappa} f$, and analogous terms
  with $a^*$ in place of $a$ and $f$ in all possible positions, with
  coefficients depending on $m$, $H$, and
  $\{\mathcal{X}_\alpha\}_{\alpha}$. Using the commutation identities
  above so that $1-\pi_\varkappa$ or $1-\pi_{\varkappa-1}$ always acts
  on an element of $\mc K_\mathrm{c}(\mf h)$, together with
  \eqref{eq:ba} and the corresponding bounds for
  $a_{j,\varkappa}, a_{j,\varkappa}^*$, each term is bounded by
  $c\varkappa^{-1}$ times a sum of norms of the form
  $\|n_j^\alpha f n_\ell^\beta\|$ with $\alpha,\beta \ge 0$ and
  $\alpha+\beta \le 2$. By complex interpolation as in the proof of
  Lemma~\ref{t:domL}, each such norm is bounded by a multiple of
  $\vertiii{f}$, which concludes the proof.
\end{proof}

\begin{lemma}
  \label{t:lem2}
  Let $R^\varkappa_\lambda := (\lambda- L_\varkappa)^{-1}$ be the
  resolvent of $L_\varkappa$.  There exists a constant $\lambda_0>0$
  depending only on $m$, $H$, and $\{\mc X_\alpha\}_{\alpha}$ such
  that for any $\varkappa\in \bb N$, $\lambda>\lambda_0$, and
  $f\in \mathcal{K}_1(\mf h)$
  \begin{equation*}
    \vertiii{ R^\varkappa_\lambda  f} \le
   \frac{1}{\lambda-\lambda_0} \,  \vertiii{f}.
  \end{equation*}
\end{lemma}

\begin{proof}
  It suffices to prove the stated bound for
  $f\in\mathcal{K}_\mathrm{c}(\mf h)$.  Set
  $g:=R_{\lambda}^\varkappa f$ and observe it belongs to
  $\mathcal{K}_\mathrm{c}(\mathfrak{h})$ and it satisfies
  \begin{align}
    \label{eq:3}
    \lambda g=f+L_\varkappa g.
  \end{align}
  To bound $\vertiii{g}$ we need to estimate $\|g\|$, $\|n^2_jg\|$,
  and $\|gn^2_j\|$ in terms of $\vertiii{f}$.  First, by \eqref{eq:3}
  and Lemma~\ref{t:domL}
  \begin{align}
    \label{eq:4}
    \lambda\|g\|
    \leq\|f\|+c\vertiii{g}.
  \end{align}
  To obtain the bound on $\| n_j^2 g\|$, we observe that
  $[n_j,a_{\ell,\varkappa}]=-\delta_{j,\ell}a_{\ell,\varkappa}$ and
  $[n_j,a^*_{\ell,\varkappa}]=\delta_{j,\ell}a^*_{\ell,\varkappa}$. 
  Hence, $n_j^2L_{\varkappa}g-L_{\varkappa}n_j^2g$ is a linear 
  combination, with coefficients depending only on $m$, $H$ and
  $\{\mathcal{X}_\alpha\}_{\alpha}$, of terms of the form
  $n_ja_{\ell,\varkappa} a_{\ell',\varkappa}g$, and analogous terms
  with one or both $a$'s replaced by $a^*$, and/or with $n_j$ or $g$
  in different positions. 
  Denoting such linear combination by $E$, \eqref{eq:3} implies
  \begin{align}
    \label{eq:5}
    \lambda n^2_jg=n_j^2f+E+L_\varkappa (n_j^2g).
  \end{align}
  Since $L_\varkappa$ is in the Gorini-Kossakowski-Lindblad-Sudarshan
  form, it is a dissipative operator on
  $\mathcal{K}_\mathrm{c}(\mf h)$, see e.g.\ \cite{Fa}.
  In particular, there exists a normalized tangent functional to
  $n_j^2g$, denoted by $\wp$, such that
  $\re\wp(L_\varkappa(n^2_jg))\le 0$.  Since $\wp(n_j^2g)=\|n_j^2g\|$,
  applying $\wp$ to both sides of \eqref{eq:5} and taking real parts
  we deduce
  \begin{equation}
    \label{eq:6}
    \lambda \|n^2_jg\|\leq \|n_j^2f\|+\|E\|.
  \end{equation}
  We next observe that the inequalities in \eqref{eq:ba} also hold
  when $a_j, a^*_j$ are replaced by  $a_{j,\varkappa}, a^*_{j,\varkappa}$. 
  Thus $\|n_ja_{\ell,\varkappa} a_{\ell',\varkappa}g\|\leq
  \|n_j\sqrt{n_\ell}\sqrt{n_{\ell'}}g\|\leq\vertiii{g}$, and similarly
  for all the analogous terms appearing in $E$. We conclude there
  exists a constant $c$, depending on $m$, $H$ and
  $\{\mathcal{X}_\alpha\}$, but independent of $\varkappa$ such that
  $\|E\|\leq c\vertiii{g}$ and therefore 
  $\lambda \|n^2_jg\|\leq \|n_j^2f\|+c\vertiii{g}$. 
  Possibly redefining the constant $c$, the same argument also yields
  $\lambda \|g n_j^2 \|\leq \|f n_j^2\|+c\vertiii{g}$, which, together
  with \eqref{eq:4}, concludes the proof.
\end{proof}

\begin{proof}[Proof of Theorem~\ref{t:sg}]
  Since the operator $L$ is dissipative, see e.g.\ \cite{Fa}, it is
  closable.  To prove that its closure $\upbar{L}$ generates a
  conservative quantum Feller semigroup, we premise few steps.

  \smallskip
  \noindent\emph{Step 1.}
  The operator $\upbar{L}$ generates a strongly continuous
  contraction semigroup $(P_t)_{t\ge 0}$ on the Banach space $\mc
  K(\mf h)$.

  In view of the dissipativity of $L$ and the Lumer-Phillips theorem,
  it is enough to show
  $\Ran(\lambda-\upbar{L})=\mc K(\mf h)$ for some $\lambda>0$, where
  $\Ran(T)$ denotes the image of the linear operator $T$. 
  To this end it suffices to show that $\Ran(\lambda-L)$ is dense in
  $\mc K(\mf h)$.

  Since $L_\varkappa$ generates a strongly continuous contraction
  semigroup, again by the Lumer-Phillips theorem, then
  $\Ran(\lambda-L_\varkappa)=\mc K(\mf h)$ for any $\varkappa\in \bb N$
  and $\lambda>0$.
  Fix $f\in\mc K_1(\mf h)$ and let $\lambda_0$ be the constant in
  Lemma~\ref{t:lem2}. Choose $\lambda>\lambda_0$
  and set $g_\varkappa:=R^\varkappa_\lambda f$,
  that belongs to $\mc K_1(\mf h)$ by Lemma~\ref{t:lem2}.
  Set finally
  $f_\varkappa :=(\lambda-L)g_\varkappa$.
  By the estimates in Lemmata~\ref{t:lem1} and \ref{t:lem2}, 
  \begin{equation}\label{eq:limitefn}
    \lim_{\varkappa\to\infty} \|f_\varkappa-f\| =
    \lim_{\varkappa\to\infty} \| (L-L_\varkappa) g_\varkappa \| \le
    \lim_{\varkappa\to\infty} \frac{c}{\varkappa}
    \vertiii{g_\varkappa} = 0,
  \end{equation}
  which, by the density of $\mc K_1(\mf h)$ in $\mc K(\mf h)$,
  concludes the proof of this step.

  \smallskip
  \noindent\emph{Step 2.}
  For each $t\ge 0$ the operator $P_t$ is the strong limit of
  $P^\varkappa_t$ as $\varkappa\to \infty$.

  We observe that Lemma~\ref{t:lem2} and the relationship between the
  resolvent and the semigroup provided by the Hille-Yoshida Theorem
  imply that for each $t\ge 0$ and $f\in \mc K_1(\mf h)$
  \begin{equation}
    \label{obs}
    \vertiii{P^\varkappa_t f} \le e^{\lambda_0 t} \vertiii{f}.
  \end{equation}

  Since $P_t$ and $P^\varkappa_t$ are contractions on $\mc K(\mf h)$
  and $\mc K_1(\mf h)$ is dense in $\mc K(\mf h)$, it is enough to
  show $\lim_{\varkappa\to\infty} \| P_t f - P^\varkappa_t f\|=0$ for each
  $f\in \mc K_1(\mf h)$.  By standard interpolation,
  \begin{equation*}
    P_t f -  P^\varkappa_t f = \int_0^t\!ds\,
    P_s (L-L_\varkappa) P^\varkappa_{t-s} f
  \end{equation*}
  and we conclude by Lemma~\ref{t:lem1} and \eqref{obs}.

  \smallskip
  \noindent\emph{Step 3.}
  Set $N := \sum_{j=1}^m n_j$. There exists a constant $c > 0$,
  depending only on $m$, $H$, and $\{\mc X_\alpha\}_\alpha$, such that
  for any $\varkappa \in \bb N$, any integer $\eta \ge \varkappa + 1$,
  and any $t \ge 0$,
  \begin{equation}\label{apN}
    P_t^\varkappa(1 + N\pi_\eta) \le e^{c t}(1 + N\pi_\eta).
  \end{equation}
 
  Since for $\eta \ge \varkappa + 1$ the projector $\pi_\eta$
  commutes with $a_{j,\varkappa}, a_{j,\varkappa}^*$, we deduce 
  $L_\varkappa(\pi_\eta) = 0$ and
  \begin{equation*}
    L_\varkappa(N\pi_\eta) = L_\varkappa(N \pi_{\varkappa+1})
    = \pi_{\varkappa+1} L_\varkappa(N\pi_{\varkappa+1}) \pi_{\varkappa+1}.
  \end{equation*}
  As $[N\pi_{\varkappa+1}, a_{\ell,\varkappa}] = -a_{\ell,\varkappa}$
  and
  $[N\pi_{\varkappa+1}, a_{\ell,\varkappa}^*] = a_{\ell,\varkappa}^*$,
  we get that $L_\varkappa(N\pi_{\varkappa+1})$ is a quadratic
  expression in $a_{j,\varkappa}, a_{j,\varkappa}^*$, $j=1,\dots,m$,
  with coefficients depending only on $m$, $H$, and
  $\{\mc X_\alpha\}_\alpha$. Hence, in view of the bounds \eqref{eq:ba},
  there exists $c> 0$ independent of $\varkappa$ such that
    \begin{equation*}
    L_\varkappa(1 + N\pi_\eta) = L_\varkappa(N\pi_{\varkappa+1})
    \le c (1 + N\pi_{\varkappa+1}) \le c (1 + N\pi_\eta).
  \end{equation*}
  By the positivity of $P_t^\varkappa$, the bound \eqref{apN} follows.

  \smallskip
  \noindent\emph{Conclusion.}
  By Steps~1 and 2, the closure $\upbar{L}$ generates a strongly
  continuous contraction semigroup $(P_t)_{t\ge 0}$ on $\mc K(\mf h)$
  which is completely positive since each $P_t^\varkappa$ is
  completely positive. Identifying $\mc K(\mf h)^{**}$ with
  $\mc B(\mf h)$ \cite[Thm.~2.4.26]{BR1}, the bi-adjoint semigroup,
  still denoted by $(P_t)_{t\ge 0}$, provides the unique weakly*
  continuous extension of $(P_t)_{t\ge 0}$ to $\mc B(\mf h)$
  \cite[Cor.~3.1.8]{BR1}.  Taking the approximate identity
  $(\pi_\varkappa)_\varkappa$ in $\mc K(\mf h)$, we have
  $P_t \pi_\varkappa \to P_t 1$ weakly* in $\mc B(\mf h)$, so
  conservativity reduces to showing $P_t 1 = 1$.
  
  Fix now $\eta_0 \in \bb N$ and take
  $\eta \ge \max\{\varkappa+1, \eta_0\}$. Since
  $\pi_\eta - \pi_{\eta_0} \le (\eta_0+1)^{-1}(1 + N\pi_\eta)$,
  Step 3 yields
  \begin{equation*}
    P_t^\varkappa(\pi_\eta - \pi_{\eta_0})
    \le \frac{e^{c t}}{\eta_0+1}(1 + N\pi_\eta).
  \end{equation*}
  Whence, given $k\in\bb Z_+^m$,
  \begin{equation*}
    \big(\mf e_k, P_t^\varkappa(\pi_{\eta} - \pi_{\eta_0})\mf e_k\big)_{\mf  h}
    \le \frac{e^{c t}}{\eta_0+1}
    \big[ 1 + (\mf e_k, N \pi_\eta \mf e_k)_{\mf  h} \big].
  \end{equation*}
  By taking the limit as $\eta\to \infty$ and using that $P_t^\varkappa 1 = 1$, 
  \begin{equation*}
    \big(\mf e_k, P_t^\varkappa \pi_{\eta_0} \mf e_k\big)_{\mf  h}
    \ge  1- \frac{e^{c t}}{\eta_0+1} ( 1 + |k|).
  \end{equation*}
  We next take, by using Step 2, the limit as $\varkappa\to\infty$ and
  then, by using the weak* continuity of $(P_t)_{t\ge 0}$, as
  $\eta_0\to \infty$.  Since $0\le P_t 1\le 1$, we conclude $(\mf e_k,
  P_t 1 \, \mf e_k)_{\mf h} \ge 1$ which yields $P_t 1 = 1$.

  To conclude, the last statement follows directly from Step~2 and
  \eqref{obs}. 
\end{proof}

\section{Stationary $L^2$ setting and adjoint generators}
\label{s:l2}

In this section we assume that the bosonic Ornstein-Uhlenbeck
semigroup admits an invariant normal state $\varrho$ and consider its
extension to the Hilbert spaces $L_s^2(\mf h,\varrho)$,
$s\in\{0,1\}$. After identifying a common core for the generator on
these spaces, we derive an explicit formula for the adjoint semigroup
and its generator.

Let $L$ be the bosonic Ornstein-Uhlenbeck operator in \eqref{eq:L},
with $Q$ and $B$ as defined in \eqref{eq:QB}.  In this section we
assume $\Spec(B)\subset\{\lambda\in\bb C\colon\re\lambda<0\}$, so
that, by Theorem~\ref{t:Meh}.(iii), the bosonic Ornstein-Uhlenbeck
semigroup $(P_t)_{t\ge 0}$ admits as unique invariant normal state the
bosonic Gaussian state $\varrho$ with parameters 0 and $C$ as defined
in \eqref{eq:12}. Recall the definition \eqref{eq:hi} of the Hilbert
spaces $L^2_s(\mf h,\varrho)$.  In view of the strong continuity of
$(P_t)_{t\ge 0}$ as a semigroup on $\mc K(\mf h)$ in
Theorem~\ref{t:sg}, the complete positivity of ${P}_t$, the
Kadison-Schwarz inequality, and the stationarity of $\varrho$, the
semigroup $({P}_{t})_{t\ge 0}$ extends to a strongly continuous
contraction semigroup on the Hilbert space
${L}_s^2(\mathfrak{h},\varrho)$, $s\in\{0,1\}$, that hereafter is
denoted by $({P}^{(2,s)}_t)_{t\ge 0}$.

As next stated, the generator of $({P}^{(2,s)}_t)_{t\ge 0}$ is still
the bosonic Ornstein-Uhlenbe\-ck operator $L$ in \eqref{eq:L}, when
regarded on a suitable domain. Recall that we have identified 
$A_0$, the algebra generated by $a_j,a_j^*$, with a
dense subset of ${L}_s^2(\mathfrak{h},\varrho)$, $s\in\{0,1\}$, see
Lemma~\ref{lem:ide}. We emphasize elements in $A_0$ are not
bounded operators on $\mf h$.

\begin{lemma}
  \label{lem:L2s}
  Let $L^{(2,s)}$ be the generator of $(P^{(2,s)}_t)_{t\ge 0}$,
  $s\in\{0,1\}$. Then $A_0$ is a core for $L^{(2,s)}$ and $L^{(2,s)}$
  coincides on $A_0$ with $L$ defined in \eqref{eq:L}.
\end{lemma}

\begin{proof}
  We first show that $A_0\subset \Dom(L^{(2,s)})$ and $L^{(2,s)}$ on
  $A_0$ coincides with $L$. Let
  $\upbar{L}$ be the generator of the
  semigroup $(P_t)_{t\ge 0}$ on $\mc K(\mf h)$.
  Since
  $\Dom(L^{(2,s)})\supset \Dom(\upbar{L}) \supset
  \mathcal{K}_\mathrm{c}(\mathfrak{h})$ and $L A_0\subset A_0$, it is
  enough, given $f\in A_0$, to exhibit a sequence
  $(f_\varkappa)_\varkappa$ with
  $f_\varkappa \in \mathcal{K}_\mathrm{c}(\mathfrak{h})$ such that
  $f_\varkappa \to f$ and $L f_\varkappa \to L f$ in
  $L^2_s(\mf h,\varrho)$.

  As $A_0$ is invariant by the Bogoljubov transformations \eqref{bog},
  we can assume, by Lemma~\ref{lem:i-iv}, that $\varrho$ is diagonal
  in the canonical basis $(\mathfrak{e}_k)_{k\in\bb Z_+^m}$  of
  $\mathfrak{h}$.
  Recall the projectors
  $\pi_\varkappa\colon\mathfrak{h}\to\mathfrak{h}$,
  $\varkappa\in\bb N$, as introduced before \eqref{eq:ajk} and note
  that, by the previous assumption, they commute with $\varrho$.
  Given $f\in A_0$, we claim the sequence $(f_\varkappa)_\varkappa$
  with
  $f_\varkappa:=f\pi_\varkappa\in\mathcal{K}_\mathrm{c}(\mathfrak{h})$
  meets the above conditions for $s=1$. Actually, the argument
  provided below also applies to the case $s=0$ for the sequence defined
  instead by $\tilde{f}_\varkappa := \pi_\varkappa f$.

  We first observe that for any $k\in\bb Z_+^m$,
  $( \mathfrak{e}_k , \varrho \, (f-f_\varkappa)^* (f-f_\varkappa)
  \mathfrak{e}_k)_\mathfrak{h} \to 0$ and
  $(\mathfrak{e}_k , \varrho \, (Lf-Lf_\varkappa)^* (Lf-Lf_\varkappa)
  \mathfrak{e}_k)_\mathfrak{h} \to 0$ as $\varkappa\to\infty$.
  By computing the trace in \eqref{eq:hi} in the
  basis $(\mathfrak{e}_k)_k$ and using dominated convergence, 
  the claim is achieved provided we show there exists a
  summable sequence $(c_k)_{k}$ such that
  \begin{equation*}
    ( \mathfrak{e}_k, \varrho\,  (f-f_\varkappa)^*
    (f-f_\varkappa) \mathfrak{e}_k)_\mathfrak{h}
    + ( \mathfrak{e}_k, \varrho \, (Lf-Lf_\varkappa)^*
    (Lf-Lf_\varkappa) \mathfrak{e}_k)_\mathfrak{h} \le c_k.
  \end{equation*}
  Readily,
  $(\mathfrak{e}_k, \varrho \, (f-f_\varkappa)^* (f-f_\varkappa)
  \mathfrak{e}_k)_\mathfrak{h} \le 4 (\mathfrak{e}_k, \varrho \, f^*f
  \mathfrak{e}_k)_\mathfrak{h}$, which is summable.
  Since $L f_\varkappa$ is a finite linear combination of products of
  at most two operators from $a_j, a_j^*$, $j=1,\dots, m$, with
  $f_\varkappa$ in any position, and each $a_j$ or $a_j^*$ maps
  $\mf h_\varkappa$ into $\mf h_{\varkappa+1}$, the exact same bound
  applies to the second term in the display above.

  To show that $A_0$ is a core, for $p\in\bb N$, let $A_{0,p}$ be the
  space of polynomials in $a_j, a_j^*$ of degree less than or equal to
  $p$.  In particular, $A_0 =\bigcup_{p} A_{0,p}$.  As follows from
  \eqref{eq:Lib} and what proven before, $L^{(2,s)} A_{0,p} \subset
  A_{0,p}$.
  Hence, as $A_{0,p}$ is finite dimensional, ${P}^{(2,s)}_t A_{0,p}
  \subset A_{0,p}$, which yields ${P}^{(2,s)}_t A_{0} \subset A_{0}$.
  Since $A_0$ is dense in $L^2_s(\mf h,\varrho)$, we conclude by
  \cite[Thm.~X.49]{RS2}.
\end{proof}

Clearly, the previous argument applies also to the commutative
case. For future reference, we provide the corresponding statement in
the following remark.

\begin{remark}
  \label{re:re}
  Assume
  $\Spec(\classic{B}) \subset \{ \lambda \in \bb C \colon \re\lambda<0
  \}$ and let $\sfrho$ be the Gaussian probability with parameters $0$
  and $\classic{C}$ as defined in \eqref{eq:cov}.  Denote by
  $(\classic{P}^{(2)}_t)_{t\ge 0}$ the classical Ornstein-Uhlenbeck
  semigroup when acting on $\classic{L}^2(\mc{R},\sfrho)$.  Then
  $\classic{A}_0$ is a core for the generator
  $\big( \classic{L}^{(2)}, \Dom(\classic{L}^{(2)}) \big)$ of
  $(\classic{P}^{(2)}_t)_{t\ge 0}$, and $\classic{L}^{(2)}$ coincides
  on $\classic{A}_0$ with $\classic{L}$ as defined in \eqref{eq:OU}.
\end{remark}

In the context of commutative Markov semigroups, when computing the
adjoint of the generator in the $L^2$ space with respect to the
invariant measure, we still get a Markov generator. In the present
framework of Ornstein-Uhlenbeck semigroups, as follows by a direct
computation, $\classic{A}_0$ is a core for $\classic{L}^{(2),*}$, the
adjoint of the generator $\classic{L}^{(2)}$ as specified in
Remark~\ref{re:re}, and $\classic{L}^{(2),*}$ on $\classic{A}_0$ has
still the form \eqref{eq:OU} with the same $\classic{Q}$ as
$\classic{L}^{(2)}$ and $\classic{B}$ replaced by $\classic{B}'$, the
adjoint of $\classic{B}$ with respect to the inner product
$\langle u,v\rangle_{\classic{C}} := \langle u, \classic{C} v\rangle$.
In contrast, in the non-commutative setting, while the adjoint of
the generator of a quantum Markov semigroup with respect to the KMS
inner product $s=1/2$ is always a quantum Markov generator
\cite{FU, KFGV}, the adjoint with respect to the GNS inner product
$s=1$ is not, in general, a Markov generator; assuming faithfulness of
the invariant normal state $\varrho$, this holds if and only if the
semigroup commutes with the modular group of $\varrho$
\cite{Al, FU, KFGV}.

In the current setting of bosonic Ornstein-Uhlenbeck semigroups, the
adjoint of the generator $L^{(2,s)}$, $s\in\{0,1\}$, can be
explicitly characterized.  Recall that $K$ is the unitary involution
of $\mc C$ defined in \eqref{defK}.

\begin{proposition}
  \label{t:adLs}
  Fix $s\in\{0,1\}$ and let $L^{(2,s)*}$ be the adjoint of
  $L^{(2,s)}$.
  Then $A_0$ is a core for $L^{(2,s)*}$ and on $A_0$ the action of 
  $L^{(2,s)*}$ coincides with the action of 
  \begin{equation}
    \label{eq:LL}
    L^{*}_s :=- \big\langle\big\langle \tbinom{\ad_a}{\ad_{a^*}} ,
    \mathcal{Q}_s \tbinom{\ad_a}{\ad_{a^*}} \big\rangle\big\rangle
    -\tfrac12 \, \Omega \big( \tbinom{\si_a}{\si_{a^*}} +
    \tbinom{\de_a}{\de_{a^*}}, \mc{B}_s \tbinom{\ad_a}{\ad_{a^*}}\big).
  \end{equation}
  Here $\mc{B}_s$ and $\mc{Q}_s=\mc{Q}_s^*$ are the operators on
  $\mc{C}$ given by
  \begin{equation}
    \label{bqstorti}
    \begin{split}
      & \mc{B}_{s} := \mc{M}_{1-s}^{-1} \mathcal{F}_{B^*}
      \mc{M}_{1-s}, 
      \\
      &\mc{Q}_s :=
      - \tfrac14 \, \big[ (\mc{B}_s^* + \mc{B}_{1-s}^*)
      \mc{F}_C 
      + \mc{F}_C (\mc{B}_s + \mc{B}_{1-s}) \big],
    \end{split}
  \end{equation}
  where $\mc M_s := \big(\mc F_C + \frac{1}{2}I\big)^{s}
  \big(\mc F_C - \frac{1}{2}I\big)^{1-s}$.
\end{proposition}

In analogy with the classical adjoint $\classic{B}'$ introduced
above, when $\mc F_C - \frac{1}{2}I > 0$, we have $\mc M_s > 0$ for
$s \in \{0,1\}$, and the operator $\mc B_s$ in \eqref{bqstorti} is
the adjoint of $\mc F_B$ on $\mc C$ with respect to the inner product
$\langle\langle \mc U, \mc M_{1-s} \mc V \rangle\rangle$.
If the strict inequality $\mc F_C - \frac{1}{2}I > 0$ fails, the
bosonic Gaussian state $\varrho$ is not faithful; however,
Proposition~\ref{t:adLs} still holds provided we
understand that $\mc M_{s}^{-1}$ in \eqref{bqstorti} denotes the
generalized inverse, i.e.\ it vanishes on $\ker \mc M_s$ and
coincides with the inverse of the restriction to $\Ran \mc M_s$.
Furthermore, $L_s^*$ has the form \eqref{eq:L} of a bosonic
Ornstein-Uhlenbeck operator if and only if
$\mc B_s, \mc Q_s \in \mc F_{\mf R}$, which for $s \in \{0,1\}$ holds
when $(P_t)_{t\ge 0}$ commutes with the modular group of $\varrho$.

To prove Proposition~\ref{t:adLs}, we first characterize the
adjoint semigroup $(P^{(2,s)*}_t)_{t\ge 0}$. Unlike
$(P^{(2,s)}_t)_{t\ge 0}$, it does not preserve the set of Weyl
operators, but it does preserve the set of complexified Weyl
operators obtained by analytic continuation of $\{W(v)\}_{v\in \mc R}$.
For $\mc{V}=\tbinom{v_1}{v_2}\in \mc C$, the \emph{complexified
Weyl operator} $\mc W(\mc V)$ on $\mf h$ is informally
$\exp\big\{\Omega\big(\mc V, \tbinom{a}{a^*}\big)\big\} =
\exp\big\{ v_2^\plus a^* - v_1^\plus a\big\}$. Since $\mc W(\mc V)$
is unbounded, taking advantage of the Campbell-Hausdorff formula, we
define it on $\mf h_0$ via the normal-ordered power series, 
\begin{equation}
  \label{CW}
  \begin{split}
  \mc W(\mc V) \, x &:= e^{ -\tfrac{1}{2} v_1^\plus \upbar{v}_2 }
  \exp\big\{ v_2^\plus a^* \big\} \exp\big\{ -v_1^\plus a \big\} \, x\\
  &\phantom{:}= e^{ -\tfrac{1}{2} v_1^\plus \upbar{v}_2 }
  \sum_{h,k \in \bb{Z}_+^m} (-1)^{|h|} \frac 1{h!\, k!}\,
  (\upbar{v}_2)^k (\upbar{v}_1)^h (a^*)^k a^h \, x,
  \end{split}
  \qquad x\in \mf h_0,
\end{equation}
which converges in $\mf h$ since any $x \in \mf h_0$ is an entire
analytic vector for $a_j, a_j^*$
\cite[Prop.~5.2.4~and~Cor.~5.2.5]{BR2}.

Clearly, $\mc W\big(\tbinom{v}{\upbar{v}}\big)= W(v)$, $v\in \mc R$.
For the complexified Weyl operators the CCR are expressed
by the analytic continuation of \eqref{eq:CCRE}, 
\begin{align}
  \label{CCREstorte}
  \mc W ( \mc U) \, \mc W (\mc V )=
  e^{ - \frac{1}2 \Omega( \mc U, \mc V)}
  \mc W (\mc U+ \mc V),
  \qquad
  \mc U, \mc V \in \mc C.
\end{align}
Furthermore, $\mc W(\mc V)^* = \mc W(-K \upbar{\mc V})$.  Finally, by
direct computation in the orthogonal basis $\{e_{h,k}\}$ of
$L^2_s(\mf h,\varrho)$ in \eqref{eq:ehk}, see also \cite{Pa} and
\cite[Ch.~3]{Co:Ro}, the normal ordered series in \eqref{CW} converges
in $L^2_s(\mf h,\varrho)$ uniformly on compact subsets of $\mc C$.
In particular, $\mc V \mapsto \mc W(\mc V)$ defines an entire analytic
map from $\mc C$ to $L^2_s(\mf h,\varrho)$, $s\in\{0,1\}$.

\begin{lemma}
  \label{t:adp2s}
  Fix $s\in\{0,1\}$ and let $(P^{(2,s)*}_t)_{t\ge 0}$ be the adjoint
  of $(P^{(2,s)}_t)_{t\ge 0}$. Then $P^{(2,s)*}_t$, $t\ge 0$, is
  characterized by
  \begin{equation}
    \label{p2s*w}
    P^{(2,s)*}_t \mc W(\mc V) =
    e^{ -\tfrac{1}{2} \langle\langle \mc V,
      \mc{C}_{s}(t) K\upbar{\mc V} \rangle\rangle} \, 
    \mc W \big( e^{t\mc B_{1-s}} \mc V \big), \qquad \mc V \in \mc C,
  \end{equation}
  where
  \begin{equation}
    \label{cstorto}
    \mc{C}_{s}(t) := -\int_0^t \! dr \,
    e^{r \mc B_{1-s}^*} \big(\mc B_{1-s}^* \mc F_C +
    \mc F_C \mc{B}_s\big) e^{r\mc{B}_s}.  
  \end{equation}
\end{lemma}

\begin{proof}
  Since the linear span of $\{\mc W(\mc U)\}_{\mc U \in \mc C}$, in
  fact even of $\{W(u)\}_{u \in \mc R}$, is dense in
  $L^2_s(\mf h,\varrho)$, the operator $P^{(2,s)*}_t$ is uniquely
  characterized by the inner products
  $\big\langle P^{(2,s)*}_t \mc W(\mc V)\,,\, \mc W(\mc U)
  \big\rangle_{\varrho,s} = \big\langle \mc W(\mc V)\,,\, P^{(2,s)}_t \mc
  W(\mc U) \big\rangle_{\varrho,s}$ for $\mc U, \mc V \in \mc C$.

  By analytic continuation of \eqref{eq:bGs} and \eqref{PaW},
  \begin{equation*}
    \begin{split}
      & \tr\big( \varrho \, \mc W(\mc U)\big)
      = e^{ -\tfrac{1}{2} \langle\langle \mc U \,,\,
        \mc F_C K\upbar{\mc U} \rangle\rangle}, \\
      & P^{(2,s)}_t \mc W(\mc U) =
      e^{ -\tfrac{1}{2}
        \langle\langle \mc U, \mc F_{C_t} K\upbar{\mc U} \rangle\rangle}
      \, \mc W \big(e^{t\mc F_B}\mc U\big).
    \end{split}
  \end{equation*}
  The CCR \eqref{CCREstorte} and few direct computations then yield
  \begin{equation}
    \label{eq:inn_prod}
    \begin{split}
      &\big\langle \mc W(\mc V) \,,\,  P^{(2,s)}_t \mc W(\mc U)
      \big\rangle_{\varrho,s}
      \\
      &\qquad
      = e^{ -\tfrac{1}{2} \, \langle\langle K\upbar{\mc V},
        \mc F_C \mc V \rangle\rangle
        - \tfrac{1}{2} \, \langle\langle \mc U,
        \mc F_C K\upbar{\mc U} \rangle\rangle
        + \big\langle\big\langle K\upbar{\mc V},
        \big(\mc F_C + \tfrac{1}{2}(-1)^s I\big)
         K\overline{e^{t\mc F_B} \mc U} \big\rangle\big\rangle}.
    \end{split}
  \end{equation}
On the other hand, assuming \eqref{p2s*w} holds and recalling that
  $K \upbar{\mc B}_s K = \mc B_{1-s}$,
  \begin{equation}
    \label{eq:inn_prod2}
    \begin{split}
      \big\langle   P^{(2,s)*}_t {\mc W} (\mc V) \,,\, \mc W(\mc U)
      \big\rangle_{\varrho,s}
      =& e^{ -\tfrac{1}{2} \, \big\langle\big\langle K\upbar{\mc V},
        \big(\mc C_{s}(t)^*
        +  e^{t\mc{B}_s^*} \mc F_C e^{t\mc B_{1-s}}\big) \mc V
        \big\rangle\big\rangle}
        \\
      &
      \cdot
        e^{ - \tfrac{1}{2} \, \langle\langle \mc U,
        \mc F_C K\upbar{\mc U} \rangle\rangle
        + \big\langle\big\langle e^{t\mc B_{1-s}} K\upbar{\mc V},
        \big(\mc F_C + \tfrac{1}{2}(-1)^s I\big) K\upbar{\mc U}
        \big\rangle\big\rangle}.
    \end{split}
  \end{equation}
  By the definition of $\mc B_s$ in \eqref{bqstorti}, we have
  \begin{equation*}
    \big(e^{t\mc B_{1-s}}\big)^* \big(\mc F_C +
    \tfrac{1}{2}(-1)^s I\big) 
    = e^{t\mc B_{1-s}^*} \big(\mc F_C + \tfrac{1}{2}(-1)^s I\big)
    = \big(\mc F_C + \tfrac{1}{2}(-1)^s I\big) e^{t\mc F_B},
  \end{equation*}
  so the cross terms in \eqref{eq:inn_prod} and \eqref{eq:inn_prod2}
  coincide (since $e^{t\mc F_B} K\upbar{\mc U} = K\overline{e^{t\mc F_B}\mc U}$).
  Finally, recalling \eqref{cstorto},  
  \begin{equation*}
    \frac{d}{dr} \big( e^{r\mc{B}_s^*} \mc F_C e^{r\mc B_{1-s}} \big)
    = e^{r\mc{B}_s^*} \big(\mc{B}_s^* \mc F_C +
    \mc F_C \mc B_{1-s}\big) 
    e^{r\mc B_{1-s}}.
  \end{equation*}
  By integrating over $r \in [0,t]$, we get
  $\mc C_{s}(t)^* + e^{t\mc{B}_s^*} \mc F_C e^{t\mc B_{1-s}} =
  \mc F_C$, so \eqref{eq:inn_prod} and \eqref{eq:inn_prod2} coincide
  for all $\mc U,\mc V \in \mc C$.
\end{proof}

\begin{proof}[Proof of Proposition~\ref{t:adLs}]
  Recall the finite-dimensional subspaces $A_{0,p}$ introduced in the
  proof of Lemma~\ref{lem:L2s}. By \eqref{CW} and the analyticity of
  $\mc V \mapsto \mc W(\mc V)$ in $L^2_s(\mf h,\varrho)$, any element
  of $A_{0,p}$ is a linear combination of partial derivatives at
  $\mc V=0$ of order at most $p$ of $\mc W(\mc V)$. Differentiating
  \eqref{p2s*w} with respect to $\mc V$ at $\mc V=0$ yields
  $P^{(2,s)*}_t A_{0,p} \subset A_{0,p}$, so $A_0$ is a core for
  $L^{(2,s)*}$ by the same argument as in Lemma~\ref{lem:L2s}.
  Similarly, by differentiating \eqref{p2s*w} at $t=0$ and then in
  $\mc V$ at $\mc V=0$ we deduce that $L^{(2,s)*}$
  coincides with $L_s^*$ on $A_0$.
\end{proof}

\section{Intertwining relationships}
\label{sec:th}

In this section we discuss the main result of the present analysis,
the intertwining relationship, in terms of the normal/anti-normal
order maps, between the bosonic Ornstein-Uhlenbeck semigroup and
suitable classical Ornstein-Uhlenbeck semigroups.

Recalling $L$ is the bosonic Ornstein-Uhlenbeck operator in
\eqref{eq:L}, we hereafter assume
$\Spec(B)\subset\{\lambda\in\bb C\colon\re\lambda<0\}$, so that, by
Theorem~\ref{t:Meh}.(iii), the semigroup generated by $L$ admits as 
stationary normal state the bosonic Gaussian state $\varrho$ with
parameters 0 and $C$ defined in \eqref{eq:12}.
According to the notation introduced in the previous section, 
$({P}^{(2,s)}_t)_{t\ge 0}$ is the 
bosonic Ornstein-Uhlenbeck semigroup acting on the 
Hilbert space ${L}_s^2(\mathfrak{h},\varrho)$, $s\in\{0,1\}$.

Let $(\sigma,D)$ be a symplectic diagonalization, as in \eqref{eq:sd},
of $C$.  Consider the Bogoljubov transformation \eqref{bog} associated
to the symplectic endomorphism $\sigma$ with $\mu=0$, and the
corresponding symplectic transformation of $\mathcal{R}$ in
\eqref{eq:w}. Set
\begin{equation}
  \label{Cpm}
  \classic{C}_\pm:= C \mp \frac12 \sigma^*\sigma 
\end{equation}
which satisfy $ \classic{C}_\pm \ge 0$ by Lemma~\ref{lem:i-iv}.(iii)-(iv).
Let also $\sfrho_\pm$ be the Gaussian probability on
$\mathcal{R}$ with parameters $0$ and $\classic{C}_\pm$.
Let finally
$\Phi\colon L^2_1(\mf h,\varrho)\to\classic{L}^2(\mathcal{R},\sfrho_+)$ and
$\Psi\colon \classic{L}^2(\mathcal{R},\sfrho_-)\to L^2_0(\mf
h,\varrho)$ be the corresponding normal/anti-normal maps as
constructed in Theorem~\ref{teo:ga}.

\begin{theorem}\label{teo:int}
  Set $\classic{B}:=B$ and
  \begin{equation}
    \label{cose+-}
    \classic{Q}_\pm:=Q\pm\frac{1}{4}(\sigma^*\sigma B+B^*\sigma^*\sigma).
  \end{equation}
  Then $\classic{Q}_\pm\ge 0$ and the classical Ornstein-Uhlenbeck
  semigroups $(\classic{P}_t^\pm)_{t\ge 0}$ with generators
  $\classic{L}_\pm$ given by \eqref{eq:OU} with $\classic{Q}$
  replaced by $\classic{Q}_\pm$ admit $\sfrho_\pm$ as invariant
  probabilities. Denoting by $\big(\classic{P}^{(2,\pm)}_t\big)_{t \ge 0}$
  their extensions to $\classic{L}^2(\mc R, \sfrho_\pm)$, for each
  $t\ge 0$,
  \begin{equation*}
    \Phi \circ {P}^{(2,1)}_t = \classic{P}^{(2,+)}_t\circ \Phi
    \qquad \textrm{and} \qquad 
    {P}^{(2,0)}_t \circ \Psi= \Psi \circ \classic{P}^{(2,-)}_t.
  \end{equation*}
\end{theorem}

As next stated, if the family $\{\mc X_\alpha\}_{\alpha}$ spans the
whole space then the classical noise is not degenerate.

\begin{remark}
  \label{t:Q>0}
  If $\Span\{\mc X_\alpha\}_{\alpha}=\mc C$, equivalently the
  inequality \eqref{eq:8} is strict, then $\classic{Q}_\pm >0$. 
\end{remark}

Recalling Definition~\ref{de:fi}, the algebraic content of the
intertwining is first established on polynomials.

\begin{lemma}
  \label{t:lemin}
  Consider the operators $L$ and $\classic{L}_\pm$ acting on ${A}_0$
  and $\classic{A}_0$, respectively.  
  Then 
  \begin{equation*}
    \Phi_+ \circ L  = \classic{L}_+ \circ \Phi_+
    \qquad \textrm{and} \qquad 
     L \circ \Psi_- = \Psi_- \circ \classic{L}_-.
  \end{equation*}
\end{lemma}

\begin{proof}
  As already observed, since $\sigma\in\mathrm{Sp}(\mathcal{R})$, the
  CCR relations \eqref{eq:CCR} and \eqref{eq:CCCR} hold also for
  $b_j,b_j^*$ and $w_j,\upbar{w}_j$, respectively.  It follows that
  \begin{equation*}
    \Phi_\pm\circ\tbinom{\si_b}{\si_{b^*}} =
    \big(\tbinom{w}{\upbar{w}}
    + i\, E_\pm\tbinom{\ad_w}{\ad_{\upbar{w}}}\big) \circ \Phi_\pm, 
    \qquad
    \Phi_\pm\circ\tbinom{\de_b}{\de_{b^*}}
    = \big(\tbinom{w}{\upbar{w}}
    - i\, E_\mp\tbinom{\ad_w}{\ad_{\upbar{w}}} \big)\circ\Phi_\pm, 
  \end{equation*}
  where $ E_+:=\begin{pmatrix}
    1 & 0\\
    0 & 0
    \end{pmatrix}
    $
    and $
       E_-=\begin{pmatrix}
      0 & 0\\
      0 & 1
    \end{pmatrix}
    $.
    In particular,
    \begin{equation*}
      \Phi_\pm \circ {\tbinom{\ad_b}{\ad_{b^*}}} =
      i\, \tbinom{\ad_w}{\ad_{\upbar{w}}} \circ \Phi_\pm.
    \end{equation*}
    Both claims are then achieved by elementary computations based
    on \eqref{bog}, \eqref{eq:w}, \eqref{eq:OU}, and \eqref{eq:L}. 
\end{proof}

\begin{proof}[Proof of Theorem \ref{teo:int}]$~$\hfill\break
  \smallskip
  \noindent
  \emph{Step 1. Proof of $\classic{Q}_\pm\geq0$.}
  Set $Q':=(\sigma^*)^{-1}Q\sigma^{-1}$ and $B':=\sigma B\sigma^{-1}$.
  Since $\sigma$ is symplectic, 
  $\mc{F}_{\sigma^{-1}}^* I \mc{F}_{\sigma^{-1}} = I$.
  Conjugating \eqref{eq:8} by $\mc{F}_{\sigma^{-1}}$ we then obtain
  \begin{equation*}
    2\mc{F}_{Q'} + \tfrac{1}{2}(I\mc{F}_{B'} + \mc{F}_{B'^*}I) \ge 0.  
  \end{equation*}
  Conjugating further by $K$ in \eqref{defK} yields
  \begin{equation*}
    2\mc{F}_{Q'} - \tfrac{1}{2}(I\mc{F}_{B'} + \mc{F}_{B'^*}I) \ge 0. 
  \end{equation*}
  We conclude by evaluating the two displayed inequalities on
  $\tbinom{w}{\upbar{w}}$, $w\in\mathcal{R}$, and setting
  $w=\sigma v$.
  As a matter of fact, this argument also yields Remark~\ref{t:Q>0}.

  \smallskip
  \noindent \emph{Step 2. Proof that $\sfrho_\pm$ is invariant for
    $(\classic{P}_t^\pm)_{t\geq0}$.}
  By Theorem~\ref{pro:OUC}.(iii), it amounts to check that
  \begin{equation*}
    \classic{C}_\pm
    = 2 \int_0^\infty\!dt \, e^{t \classic{B}^*} \classic{Q}_\pm
    e^{t \classic{B}}. 
  \end{equation*} 
  Recalling \eqref{cose+-} and \eqref{eq:cov}, the right hand side
  above is equal to
  \begin{equation*}
    \begin{split}
      & 2\int_0^\infty \!dt\, e^{tB^*} \big( Q\pm \frac14
      (\sigma^*\sigma B+B^*\sigma^*\sigma)\big)
      e^{tB} \\
      & = C\pm\frac12 \int_0^\infty \!dt\, \frac{d}{dt}
      \big( e^{tB^*}\sigma^*\sigma e^{tB} \big)
      = C\mp\frac12 \sigma^*\sigma,
    \end{split}
  \end{equation*}
  and we conclude by \eqref{Cpm}.

  \smallskip  
  \noindent \emph{Step 3. Proof of the intertwining relationships.}
  In view of Lemma~\ref{lem:L2s} and Remark~\ref{re:re}, they follow
  directly from Lemma~\ref{t:lemin}. 
\end{proof}

\section{Sectorial and spectral properties}
\label{sec:sp}

In this section, exploiting the intertwining in Theorem~\ref{teo:int}
and the analysis of the classical case in \cite{CFMP, MPP}, we study
the bosonic Ornstein-Uhlenbeck generator acting on the Gaussian
Hilbert spaces $L_s^2(\mathfrak{h},\varrho)$, $s\in [0,1]$,
\eqref{eq:hi}. We first prove, as a novel result, that $-L^{(2,s)}$
is sectorial with sharp angle determined by a finite-dimensional
operator on $\mc C$. Combining this with the explicit adjoint in
Proposition~\ref{t:adLs} yields the compactness of the resolvent and
semigroup, from which we recover the full spectrum recently obtained
in \cite{Fa:Li} via quantum characteristic functions.

Throughout this section we assume
$\Spec(B)\subset \{\lambda\in\bb{C}\colon \re\lambda <0\}$ and the
non-degeneracy condition
$\Span\{\mathcal{X}_\alpha\}_\alpha=\mathcal{C}$. By
Remark~\ref{t:Q>0}, $\classic{Q}_\pm >0$, which is the ellipticity
assumption in \cite{CFMP} and ensures that the invariant Gaussian
probabilities $\sfrho_\pm$ have full support as required in
\cite{MPP}. Moreover, as noted below Theorem~\ref{t:Meh}, the
invariant normal state $\varrho$ is faithful, namely
$\mc F_C - \tfrac12 I > 0$.
Consequently, for each $s \in [0,1]$ the inner product \eqref{eq:hi}
is non-degenerate, and by complex interpolation between the endpoints
$s \in \{0,1\}$, $(P_t)_{t\ge 0}$ extends to a strongly continuous
contraction semigroup $(P_t^{(2,s)})_{t\ge 0}$ on
$L_s^2(\mf h,\varrho)$ whose generator $L^{(2,s)}$ has $A_0$ as a
core and coincides with $L$ on $A_0$, as in Lemma~\ref{lem:L2s}.
Furthermore, let $\tau_t(f) := \varrho^{it} f \varrho^{-it}$,
$t \in \bb R$, be the modular group of $\varrho$, whose analytic
continuation $\tau_{-is}(f) = \varrho^s f \varrho^{-s}$ leaves $A_0$
invariant. Since $\langle f, g\rangle_{\varrho,s} =
\langle \tau_{-is}(f), g\rangle_{\varrho,0}$ for $f,g \in A_0$,
Proposition~\ref{t:adLs} extends verbatim to any $s \in [0,1]$
with $\mc B_s$ and $\mc Q_s$ given by \eqref{bqstorti}. In
particular, at the symmetric KMS point $s = 1/2$, the weight
$\mc M_{1/2} = \big(\mc F_C^2 - \tfrac14 I\big)^{1/2}$ commutes with
$K$, so $\mc B_{1/2}, \mc Q_{1/2} \in \mc F_{\mf R}$ and $L_{1/2}^*$
has the form \eqref{eq:L} of a bosonic Ornstein-Uhlenbeck operator
\cite{FU, PSU}.

\subsection*{Analyticity of the semigroup}

Let $T$ be a closed densely defined operator on the complex Hilbert
space $\mathcal{H}$.  Recall that $T$ is \emph{sectorial} if there
exists $\theta\in[0,\pi/2)$ such that
$(x,Tx)_{\mathcal{H}}\in\overline{\Sigma}_\theta$ for any
$x\in\Dom(T)$, where
\begin{align*}
  \Sigma_\theta :=\{re^{i\alpha}\in\bb C\colon r>0,\, |\alpha|<\theta\}.
\end{align*}
The \emph{angle of sectoriality} of $T$, denoted by $\theta_0(T)$, is
the minimal $\theta\in[0,\pi/2)$ such that the above condition is met;
note that this implies $\Spec(T)\subset \upbar{\Sigma}_{\theta_0(T)}$.

Assume that $-T$ generates a strongly continuous contraction semigroup
$(P_t)_{t\geq 0}$ on $\mathcal{H}$ so that $-T$ is m-accretive by the
Lumer-Phillips theorem. Then $(P_t)_{t\ge 0}$ extends to a contraction
analytic semigroup in the sector $\Sigma_{\pi/2-\theta}$ if and only
if $T$ is sectorial and $\theta_0(T)\le \theta$, see e.g.\
\cite[Thm.~IX.1.24]{Kato} or \cite[Thm.~X.52]{RS2}.

As we next state, under the conditions specified above, $-L^{(2,s)}$
is a sectorial operator for any $s \in [0,1]$, so that
$(P^{(2,s)}_t)_{t\geq0}$ extends to a contraction analytic semigroup.
The corresponding sharp angle of sectoriality is determined in terms
of an operator on the finite-dimensional space $\mc C$.
Recall the weight introduced in Proposition~\ref{t:adLs},
$\mc M_s= \big(\mc F_C + \frac{1}{2}I\big)^{s} \big(\mc F_C -
\frac{1}{2}I\big)^{1-s}$, that we now consider for $s\in[0,1]$.

\begin{theorem}
  \label{teo:alb}
  Assume $\Span\{\mc X_\alpha\}_\alpha=\mc C$,
  fix $s\in [0,1]$, and set $\mc G_s := \mc M_{s} \mc F_B$.
  The operator $-\mc G_s$ is sectorial with angle
  $\theta_0(-\mc G_s) = \theta_0(-\mc G_{1-s}) \le \theta_0(-\mc G_0)
  = \theta_0(-\mc G_1)$.
  Furthermore, the generator $-L^{(2,s)}$ is sectorial on
  $L^2_s(\mf h,\varrho)$ with angle $\theta_0(- L^{(2,s)}) =
  \theta_0(-\mc G_s)$.
\end{theorem}

Recalling \eqref{eq:ehk}, given $\varkappa \in \bb Z_+$ set
$\mc H_\varkappa := \Span\{e_{h,k} \colon |h|+|k|=\varkappa\}$.
Since the Bogoljubov transformation \eqref{bog} leaves $\mc H_\varkappa$
invariant and brings $\varrho$ into diagonal form in the number basis of
$b_1^*b_1,\dots,b_m^*b_m$, the family $\{e_{h,k}\}$ is orthogonal in
$L_s^2(\mf h,\varrho)$, $s \in [0,1]$, with normalizations
\begin{equation}\label{eq:a_s}
  \|e_{h,k}\|_{\varrho,s}^2 = h!k!
  \big(d-\tfrac12\big)^{sh + (1-s)k}
  \big(d+\tfrac12\big)^{(1-s)h + sk},
  \qquad h,k\in\bb Z_+^m,
\end{equation}
interpolating \eqref{eq:a}. As
$\Span\big\{\mc H_\varkappa \colon \varkappa\in \bb Z_+\big\}=A_0$ is
dense, $L_s^2(\mf h,\varrho)$ decomposes into
the orthogonal Hilbert direct sum
\begin{equation}\label{sum}
  L_s^2(\mf h,\varrho)
  = \bigoplus_{\varkappa \in \bb Z_+} \mc H_\varkappa.
\end{equation}

\begin{lemma}
  \label{t:nr}
  Fix $s\in [0,1]$ and set
  \begin{equation}\label{eq:hatG}
    \widehat{\mc G}_s := \mc M_s^{1/2} \mc F_B \mc M_s^{-1/2}.
  \end{equation}
  For each $\varkappa \in \bb Z_+$, the subspace $\mc H_\varkappa$ is
  left invariant by $L^{(2,s)}$ and the analytic continuation
  $P_\zeta^{(2,s)}\big|_{\mc H_\varkappa} := e^{\zeta L^{(2,s)}|_{\mc H_\varkappa}}$,
  $\zeta \in \bb C$, satisfies
  \begin{equation}\label{eq:dis}
    \big\| P_\zeta^{(2,s)}\big|_{\mc H_\varkappa}
    \big\|_{L^2_s(\mf h,\varrho)\to L^2_s(\mf h,\varrho)}
    = \big\| e^{\zeta \widehat{\mc G}_s} \big\|_{\mc C \to \mc C}^\varkappa,
    \qquad \zeta \in \bb C.
  \end{equation}
\end{lemma}

\begin{proof}
  Let $(\sigma,D)$ be a symplectic diagonalization of $C$ as in
  \eqref{eq:sd}, and set $B':=\sigma B \sigma^{-1}$. Since
  $\sigma\in\mathrm{Sp}(\mc{R})$, we have
  $\mc{F}_{\sigma^*}I\mc{F}_{\sigma}=I$, so that
  \begin{equation}\label{eq:FD}
    \mc{M}_s = \mc{F}_{\sigma^*}
    \big(\mc{F}_D + \tfrac{1}{2} I\big)^s
    \big(\mc{F}_D - \tfrac{1}{2} I\big)^{1-s}
    \mc{F}_\sigma > 0.
  \end{equation}
  Since $L^{(2,s)}$ coincides on $A_0$ with $L$ independently of $s$,
  its algebraic action on the basis $\{e_{h,k}\}$ in \eqref{eq:ehk}
  mirrors that of $\classic{L}^{(2)}_\pm$ on the Hermite polynomials
  \eqref{eq:HC} via Theorem~\ref{teo:int}. Combining
  \cite[\S~3]{CFMP} with the normalizations \eqref{eq:a_s} and
  \eqref{eq:FD}, we obtain $L^{(2,s)}\mc{H}_\varkappa \subset
  \mc{H}_\varkappa$ and
  \begin{equation*}
    \big\| P_\zeta^{(2,s)}\big|_{\mc{H}_\varkappa}
    \big\|_{L^2_s(\mf h,\varrho)\to L^2_s(\mf h,\varrho)}
    = \big\| e^{\zeta \mc D_s^{1/2} \mc F_{B'} \mc D_s^{-1/2}}
    \big\|_{\mc C \to \mc C}^\varkappa,
    \qquad \zeta \in \bb C,
  \end{equation*}
  where $\mc D_s := (\mc F_D + \tfrac12 I)^s (\mc F_D - \tfrac12 I)^{1-s}$.
  Since $\mc U_s := \mc D_s^{1/2} \mc F_\sigma \mc M_s^{-1/2}$ is
  unitary on $\mc C$ by \eqref{eq:FD} and satisfies
  $\mc D_s^{1/2} \mc F_{B'} \mc D_s^{-1/2} = \mc U_s \widehat{\mc G}_s
  \mc U_s^*$, \eqref{eq:dis} follows.
\end{proof}

\begin{proof}[Proof of Theorem~\ref{teo:alb}] We split the proof into
  three steps. 

  \smallskip
  \noindent\emph{Step 1.}
  For each $s \in [0,1]$, $-\mc G_s$ is sectorial and
  $\theta_0(-\mc G_s) = \theta_0(-\mc G_{1-s}) \le \theta_0(-\mc G_0)
  = \theta_0(-\mc G_1)$.

  For $s \in \{0,1\}$, the weight $\mc M_s$ simplifies to
  $\mc M_s = \mc F_C + \tfrac12(-1)^s I$. Since $B^*C+CB=-2Q$ by
  \eqref{eq:12}, for any $\mc V \in \mc C$ we have
  \begin{equation}\label{eq:pr}
    \re\langle\langle \mc V, -\mathcal{G}_s \mc V \rangle\rangle =
    \big\langle\big\langle \mc V ,
    \big( \mathcal{F}_Q - \tfrac14 (-1)^s
    (I\mathcal{F}_B+\mathcal{F}_{B^*}I) \big) \mc V \big\rangle\big\rangle.
  \end{equation}
  For $s=1$, the right-hand side is strictly positive for $\mc V \neq 0$
  by the assumed strict inequality in \eqref{eq:8}; for $s=0$, it is
  likewise strictly positive since $KIK=-I$ and
  $K\mc F_\varphi K = \upbar{\mc F}_\varphi$, $\varphi\in\mf R$, as in
  the proof of Lemma~\ref{lem:i-iv}.(ii). Since $\mc C$ is
  finite-dimensional, $\mc G_s$ generates a contraction semigroup and
  $-\mc G_s$ is sectorial for $s\in\{0,1\}$. Moreover, since
  $K \mc M_s K = \upbar{\mc M}_{1-s}$ and $K \mc F_B K = \upbar{\mc F}_B$,
  we have $K \mc G_s K = \upbar{\mc G}_{1-s}$ for any $s \in [0,1]$,
  so $\theta_0(-\mc G_s) = \theta_0(-\mc G_{1-s})$ and in particular
  $\theta_0(-\mc G_0) = \theta_0(-\mc G_1)$.

  For $\mc U \in \mc C$, setting $\mc V := \mc M_s^{-1/2}\mc U$ gives
  $\langle\langle \mc U, -\widehat{\mc G}_s \mc U\rangle\rangle =
  \langle\langle \mc V, -\mc G_s \mc V\rangle\rangle$, so
  $\theta_0(-\widehat{\mc G}_s) = \theta_0(-\mc G_s)$. Set
  $\eta_0 := \frac{\pi}{2} - \theta_0(-\mc G_0) \in (0,\frac{\pi}{2}]$
  and fix $\zeta \in \Sigma_{\eta_0}$. By \cite[Thm.~IX.1.24]{Kato},
  $\|e^{\zeta \widehat{\mc G}_s}\|_{\mc C \to \mc C} \le 1$ for
  $s \in \{0,1\}$. Since $\mc M_{iy}$ is unitary on $\mc C$ for any
  $y \in \bb R$, the entire operator-valued function
  $z \mapsto \mc M_z^{1/2} e^{\zeta \mc F_B} \mc M_z^{-1/2}$ has
  operator norm
  $\|e^{\zeta \widehat{\mc G}_0}\|_{\mc C \to \mc C} \le 1$ on
  $\{\re z = 0\}$ and
  $\|e^{\zeta \widehat{\mc G}_1}\|_{\mc C \to \mc C} \le 1$ on
  $\{\re z = 1\}$. By the Hadamard three-lines theorem,
  $\|e^{\zeta \widehat{\mc G}_s}\|_{\mc C \to \mc C} \le 1$ for all
  $s \in [0,1]$ and $\zeta \in \Sigma_{\eta_0}$, whence
  $-\widehat{\mc G}_s$, and thus $-\mc G_s$, is sectorial with
  $\theta_0(-\mc G_s) \le \theta_0(-\mc G_0)$ again by
  \cite[Thm.~IX.1.24]{Kato}.

  \smallskip
  \noindent\emph{Step 2.}
  Fix $s \in [0,1]$ and set $\eta_s:=\frac{\pi}{2} -\theta_0(-\mc G_s)$.
  The semigroup $(P_t^{(2,s)})_{t\ge 0}$ extends to a contraction
  analytic semigroup in $\Sigma_{\eta_s}$.

  By Step~1, $\|e^{\zeta \widehat{\mc G}_s}\|_{\mc C \to \mc C} \le 1$
  for all $\zeta \in \Sigma_{\eta_s}$. By Lemma~\ref{t:nr}
  and \eqref{sum}, for each $\zeta \in \Sigma_{\eta_s}$ the orthogonal
  direct sum
  $P_\zeta^{(2,s)} := \bigoplus_{\varkappa \in \bb Z_+}
  P_\zeta^{(2,s)} \big|_{\mc H_\varkappa}$ defines a contraction on
  $L_s^2(\mf h,\varrho)$. Moreover, $P_\zeta^{(2,s)}$ is the strong
  limit as $p \to \infty$, uniformly for $\zeta \in \Sigma_{\eta_s}$,
  of the holomorphic partial sums
  $\bigoplus_{\varkappa=0}^p P_\zeta^{(2,s)}\big|_{\mc H_\varkappa}$.
  Hence $P_\zeta^{(2,s)}$, $\zeta \in \Sigma_{\eta_s}$, is a
  contraction analytic semigroup extending $(P_t^{(2,s)})_{t\ge 0}$.

  \smallskip
  \noindent\emph{Step 3.}
  For each $s \in [0,1]$, $-L^{(2,s)}$ is sectorial and
  $\theta_0(-L^{(2,s)}) = \theta_0(-\mc G_s)$.

  By Step~2, $-L^{(2,s)}$ is sectorial and
  $\theta_0(-L^{(2,s)}) \le \frac{\pi}{2} - \eta_s = \theta_0(-\mc G_s)$.
  Conversely, set $\theta := \theta_0(-L^{(2,s)})$, so that
  $(P_t^{(2,s)})_{t\ge 0}$ extends to a contraction analytic semigroup
  in $\Sigma_{\pi/2 - \theta}$. Restricting to $\mc H_1$ and applying
  Lemma~\ref{t:nr} for $\varkappa = 1$ gives
  $\| e^{\zeta \widehat{\mc G}_s} \|_{\mc C \to \mc C}
  = \| e^{\zeta L^{(2,s)}|_{\mc H_1}} \|_{L^2_s(\mf h,\varrho)\to L^2_s(\mf h,\varrho)}
  \le 1$ for all $\zeta \in \Sigma_{\pi/2 - \theta}$, which yields
  $\theta_0(-\mc G_s) = \theta_0(-\widehat{\mc G}_s) \le \theta$.
\end{proof}

\subsection*{Compactness of the resolvent}

We here prove that for $s \in [0,1]$ the generator $L^{(2,s)}$
has compact resolvent, and therefore purely discrete spectrum.  In
view of the sectoriality already proven, the claim is achieved by
showing the compactness of the resolvent of its self-adjoint part.

\begin{lemma}\label{t:sym}
  Assume $\Span\{\mc X_\alpha\}_\alpha=\mc C$ and fix $s\in[0,1]$.
  Let $L_{\mathrm{sym}}^{(2,s)}$ be the closure of the symmetric
  operator $\frac12\big(L^{(2,s)} + L^{(2,s)*}\big)$ densely defined
  on $A_0$.
  Then $L_{\mathrm{sym}}^{(2,s)}$ is self-adjoint and its resolvent
  $(\lambda - L_{\mathrm{sym}}^{(2,s)})^{-1}$, $\lambda>0$, is compact.
\end{lemma}

\begin{proof}
  By Lemma~\ref{lem:L2s} and Proposition~\ref{t:adLs}, $A_0$ is a core
  for both $L^{(2,s)}$ and $L^{(2,s)*}$, and
  $\frac12\big(L^{(2,s)} + L^{(2,s)*}\big)$ coincides with
  $\frac12(L + L_s^*)$ on $A_0$. By Lemma~\ref{t:nr} and the
  orthogonal decomposition \eqref{sum}, each finite-dimensional subspace
  $\mc H_\varkappa$, $\varkappa \in \bb Z_+$, reduces $L^{(2,s)}$ and
  is therefore invariant under $L_{\mathrm{sym}}^{(2,s)}$. Since
  $A_0 = \Span\{\mc H_\varkappa \colon \varkappa \in \bb Z_+\}$ is a
  dense union of finite-dimensional invariant subspaces,
  $L_{\mathrm{sym}}^{(2,s)}$ is self-adjoint and satisfies
  $\langle f, -L_{\mathrm{sym}}^{(2,s)} f \rangle_{\varrho,s} =
  \re \langle f, -L^{(2,s)} f \rangle_{\varrho,s}$ for all $f \in A_0$.

  In view of \eqref{sum} and the spectral theorem, to prove
  compactness of the resolvent it suffices to show that the smallest
  eigenvalue of $-L_{\mathrm{sym}}^{(2,s)}\big|_{\mc H_\varkappa}$
  diverges to $+\infty$ as $\varkappa \to \infty$. By
  Theorem~\ref{teo:alb}, $-L^{(2,s)}$ is sectorial, while by the proof
  of Lemma~\ref{t:nr} and the assumption
  $\Spec(B) \subset \{\re\lambda < 0\}$, the restriction
  $L^{(2,s)}\big|_{\mc H_1}$ is invertible. Consequently,
  $\langle f, -L_{\mathrm{sym}}^{(2,s)} f \rangle_{\varrho,s} =
  \re\langle f, -L^{(2,s)} f \rangle_{\varrho,s} > 0$ for every
  non-zero $f \in \mc H_1$, so the eigenvalues $\mu_1,\dots,\mu_{2m}$
  of $-L_{\mathrm{sym}}^{(2,s)}\big|_{\mc H_1}$ satisfy
  $\mu_* := \min_j \mu_j > 0$.

  Let $\psi_1,\dots,\psi_{2m}$ be a corresponding eigenbasis of
  $\mc H_1$. Since $[\psi_j,\psi_\ell] \in \bb C 1$ and commutators
  lower polynomial degree by $1$, the orthogonal projections
  $v_\alpha$ onto $\mc H_\varkappa$ of the ordered monomials
  $\psi_1^{\alpha_1}\cdots\psi_{2m}^{\alpha_{2m}}$ with
  $|\alpha|=\varkappa$ form a basis of $\mc H_\varkappa$, and
  \eqref{eq:L}--\eqref{eq:LL} give
  \begin{equation*}
    -L_{\mathrm{sym}}^{(2,s)}(\psi_1^{\alpha_1}\cdots\psi_{2m}^{\alpha_{2m}})
    = \Big(\sum_{j=1}^{2m} \alpha_j \mu_j\Big)
    \psi_1^{\alpha_1}\cdots\psi_{2m}^{\alpha_{2m}} + R_\alpha
  \end{equation*}
  with $R_\alpha \in \bigoplus_{j < \varkappa} \mc H_j$. Projecting
  orthogonally onto $\mc H_\varkappa$ annihilates $R_\alpha$ and yields
  $-L_{\mathrm{sym}}^{(2,s)} v_\alpha = \big(\sum_{j=1}^{2m} \alpha_j
  \mu_j\big) v_\alpha$. Thus the eigenvalues of
  $-L_{\mathrm{sym}}^{(2,s)}\big|_{\mc H_\varkappa}$ are given by
  $\sum_{j=1}^{2m} \alpha_j \mu_j \ge \varkappa \mu_* \to +\infty$,
  which concludes the proof.
\end{proof}

Thanks to Theorem~\ref{teo:alb} and \cite[Thm.~VI.3.3]{Kato}, the
following statement is a direct consequence of Lemma~\ref{t:sym}.
For analytic semigroups, compactness of the resolvent implies
indeed compactness of the semigroup.

\begin{proposition}\label{t:lor}
  Assume $\Span\{\mc X_\alpha\}_\alpha=\mc C$ and fix $s\in[0,1]$.
  Then the resolvent of $L^{(2,s)}$ is compact and $P_t^{(2,s)}$ is a
  compact operator on $L_s^2(\mf h,\varrho)$ for any $t > 0$. In
  particular, $L^{(2,s)}$ has purely discrete spectrum.
\end{proposition}

\subsection*{Spectrum of the generator}

As in the classical case \cite{MPP}, the spectrum of the bosonic
Ornstein-Uhlenbeck generator on the Gaussian Hilbert space
$L^2_s(\mf h,\varrho)$ consists of linear combinations with positive
integer coefficients of the eigenvalues of $B$; in particular,
$\Spec(L^{(2,s)})$ does not depend on $s$.
We emphasize that this discrete spectral picture depends crucially on
working in the weighted spaces $L^2_s(\mf h,\varrho)$; when the
generator is realized on the $C^*$-algebra $\mc K(\mf h)$, on
$\mc B(\mf h)$, or on the predual space of trace-class operators, its
spectrum instead fills the entire closed left half-plane
$\{\lambda\in\bb C\colon \re\lambda \le 0\}$ \cite{CFL, Fa:Li},
as in the classical case \cite{LMP, MPP}.
For the symmetric case the discrete characterization on
$L^2_s(\mf h,\varrho)$ was obtained in \cite{Be:DS:Po, CFL, PSU}, and
for the general non-symmetric case in \cite{Fa:Li} via quantum
characteristic functions.
We here show how this characterization is directly deduced from the
intertwining in Theorem~\ref{teo:int} and the spectral analysis of
classical Ornstein-Uhlenbeck generators in \cite{MPP}.

\begin{theorem}\label{cor:spe}
  Assume $\Span\{\mc X_\alpha\}_\alpha=\mc C$ and fix $s\in[0,1]$.
  Let $\lambda_1,\dots,\lambda_r$ be the distinct eigenvalues of $B$.
  Then
  \begin{equation*}
    \Spec(L^{(2,s)})
    = \bigcup_{n\in\bb Z_+^r}\Big\{\sum_{j=1}^r n_j\lambda_j\Big\}.
  \end{equation*}
\end{theorem}

\begin{lemma}
  \label{lem:int}
  Fix $s\in[0,1]$. Let $\lambda$ be an eigenvalue of $L^{(2,s)}$ with
  finite multiplicity and let $f\in\Dom(L^{(2,s)})$ be a corresponding
  eigenvector. Then $f\in A_0$.
\end{lemma}

\begin{proof}
  By \eqref{sum},
  write $f=\sum_{\varkappa\in\bb Z_+} f_\varkappa$ with
  $f_\varkappa \in \mc{H}_\varkappa$.
  Since $f\in\Dom(L^{(2,s)})$, we can also decompose
  $L^{(2,s)}f = \sum_{\varkappa\in\bb Z_+} g_\varkappa$ with
  $g_\varkappa \in \mc{H}_\varkappa$. By Lemma~\ref{lem:L2s},
  Proposition~\ref{t:adLs}, Lemma~\ref{t:nr}, and \eqref{sum}, each
  finite-dimensional subspace $\mc H_\varkappa$ is contained in
  $\Dom(L^{(2,s)}) \cap \Dom(L^{(2,s)*})$ and reduces $L^{(2,s)}$.
  Taking the inner product with any $h \in \mc H_\varkappa$ yields
  \begin{equation*}
    \lambda \langle h, f_\varkappa \rangle_{\varrho,s}
    = \langle h, L^{(2,s)} f \rangle_{\varrho,s}
    = \langle h, g_\varkappa \rangle_{\varrho,s}
    = \langle h, L^{(2,s)} f_\varkappa \rangle_{\varrho,s}.
  \end{equation*}
  Hence each non-zero component $f_\varkappa$ is an eigenvector of
  $L^{(2,s)}$ with eigenvalue $\lambda$. By the assumption of finite
  multiplicity, $f_\varkappa \neq 0$ for at most finitely many
  $\varkappa \in \bb Z_+$, so $f \in A_0$.
\end{proof}

\begin{proof}[Proof of Theorem~\ref{cor:spe}]
  By Proposition~\ref{t:lor}, $L^{(2,s)}$ has purely discrete spectrum,
  so any $\lambda \in \Spec(L^{(2,s)})$ is an eigenvalue of finite
  multiplicity and, by Lemma~\ref{lem:int}, any corresponding
  eigenvector belongs to $A_0$. Since $L^{(2,s)}$ coincides on $A_0$
  with $L$ independently of $s$, $\Spec(L^{(2,s)})$ does not depend on
  $s \in [0,1]$. At the endpoints $s \in \{0,1\}$, the bijective
  intertwining relationships in Lemma~\ref{t:lemin} and Remark~\ref{re:re}
  yield $\Spec(L^{(2,1)}) \subset \Spec(\classic{L}_+^{(2)})$ and
  $\Spec(\classic{L}_-^{(2)}) \subset \Spec(L^{(2,0)})$. Since
  $\Spec(\classic{L}_+^{(2)}) = \Spec(\classic{L}_-^{(2)})
  = \bigcup_{n\in\bb Z_+^r}\big\{\sum_{j=1}^r n_j\lambda_j\big\}$
  by \cite[Thm.~3.1]{MPP}, the claim follows.
\end{proof}

\subsection*{Comparison with literature}

We conclude by comparing the spectral analysis carried out in this
section with the results in \cite{Fa:Li, Fa:Po:Sa:Um, Li}. For
$s\in [0,1]$, those articles consider the \emph{Poincar\'e constant}
\begin{equation*}
  \mathrm{c}_s(L) := \inf_{\substack {f \neq 0  \\
      \langle 1, f \rangle_{\varrho,s} = 0}}
  \frac{\re \langle f, - L^{(2,s)} f \rangle_{\varrho,s} }
  { \langle f, f \rangle_{\varrho,s}},
\end{equation*}
which is there referred to as ``spectral gap''. Because $L^{(2,s)}$ is
not normal in general, $\mathrm{c}_s(L)$ does not coincide with the
\emph{spectral gap}
\begin{equation*}
  \gap\big(L^{(2,s)}\big) := \inf \big\{ \re \lambda \colon
  \lambda \in \Spec\big(-L^{(2,s)}\big) \setminus \{0\} \big\}.
\end{equation*}
In fact, $\mathrm{c}_s(L)$ coincides with the spectral gap of the
symmetrized generator $L_{\mathrm{sym}}^{(2,s)}$. Dynamically,
$\mathrm{c}_s(L)$ governs the exponential contraction
$\|P_t^{(2,s)} f - \varrho(f) 1\|_{\varrho,s} \le e^{-\mathrm{c}_s(L)
  t} \|f - \varrho(f) 1\|_{\varrho,s}$ for all $t \ge 0$, whereas
$\gap\big(L^{(2,s)}\big)$ determines the sharp asymptotic decay as
$t \to \infty$ once transient non-normal growth has subsided.

Assume $\Spec(B) \subset \{\lambda \in \bb C \colon \re \lambda < 0\}$
and $\Span\{\mc X_\alpha\}_\alpha=\mc C$. By Theorem~\ref{cor:spe},
$\gap\big(L^{(2,s)}\big) = \inf\big\{ \re(-\lambda) \colon \lambda\in
\Spec (B) \big\}$, independently of $s\in [0,1]$; as shown in
\cite{Fa:Li}, this formula remains valid when the non-degeneracy
condition $\Span\{\mc X_\alpha\}_\alpha=\mc C$ is weakened to the
faithfulness of $\varrho$. On the other hand, by the arguments in
Lemmata~\ref{t:nr} and \ref{t:sym}, the restriction of $L^{(2,s)}$ to
$\mc H_1$ is unitarily equivalent to $\widehat{\mc G}_s$ in
\eqref{eq:hatG} and the infimum defining $\mathrm{c}_s(L)$ is attained
on $\mc H_1$. Consequently, $\mathrm{c}_s(L)$ equals the smallest
eigenvalue of the $2m\times 2m$ Hermitian matrix
$-\frac12\big(\widehat{\mc G}_s + \widehat{\mc G}_s^*\big)$,
generalizing the explicit expressions obtained in \cite{Fa:Po:Sa:Um,
  Li} for $s \in \{0, 1/2, 1\}$.

From an operator standpoint, $\mathrm{c}_s(L)$ is directly tied to the
sectoriality of $-L^{(2,s)}$. By Theorem~\ref{teo:alb},
$\theta_0(-L^{(2,s)}) = \theta_0(-\mc G_s) \le \theta_0(-\mc G_0)$,
which implies $\mathrm{c}_s(L) > 0$ for $s \in [0,1]$. Moreover,
complex interpolation of the contraction semigroups
$(P_t^{(2,s)})_{t\ge 0}$ on the subspace of $L^2_s(\mf h,\varrho)$
orthogonal to $1$ yields the concavity of $s \mapsto \mathrm{c}_s(L)$
on $[0,1]$. Since $\mathrm{c}_0(L) = \mathrm{c}_1(L)$, it follows
that $\mathrm{c}_{1/2}(L) \ge \mathrm{c}_s(L) \ge \mathrm{c}_1(L)$ for
all $s \in [0,1]$, in agreement with the general results in \cite{Wi}
comparing KMS and GNS Poincar\'e constants. At the endpoints
$s \in \{0,1\}$, strict positivity of $\mathrm{c}_s(L)$ is equivalent to
the sectoriality of $-L^{(2,s)}$ and requires
$\Span\{\mc X_\alpha\}_\alpha = \mc C$, as $\mathrm{c}_1(L)$ can
vanish when $\varrho$ is merely faithful \cite{Fa:Po:Sa:Um}. In the
interior $s \in (0,1)$, the angle $\theta_0(-L^{(2,s)})$ can be
strictly smaller than $\theta_0(-\mc G_0)$. For instance, under KMS
detailed balance $\theta_0(-L^{(2,1/2)}) = 0$ and
$\mathrm{c}_{1/2}(L) = \gap(L^{(2,1/2)})$ \cite{FU, PSU}, while, in
general, $\mathrm{c}_{1/2}(L)$ can remain strictly positive even when
$\mathrm{c}_1(L) = 0$ \cite{Fa:Po:Sa:Um, Li, Wi}.

\section*{Acknowledgments}
I thank A. De Sole, G. Posta, and C. Presilla for actively taking part
in discussions in the early stages of this work.

\section*{Declarations}

\noindent\textbf{Funding.}
This work was co-funded by the European Union (ERC CoG KiLiM, project
number 101125162).

\noindent\textbf{Competing interests.}
The author has no competing interests to declare that are relevant to
the content of this article.

\noindent\textbf{Data availability.}
Data sharing is not applicable to this article as no datasets were
generated or analysed during the current study.

\noindent\textbf{Use of AI.}
In preparing this manuscript, the author used LLMs (Gemini)
exclusively to verify linear algebra identities, locate and summarize
relevant literature, and improve the final presentation. The author
reviewed all output and takes full responsibility for the
mathematical accuracy and content of the article.

\end{document}